\documentclass[aps,prd,amssymb,amsmath,amsfonts,superscriptaddress,nofootinbib,eqsecnum,reprint,showpacs,longbibliography]{revtex4-2}
\usepackage{graphicx}
\usepackage{bm}
\usepackage{color}
\usepackage{cancel} 
\usepackage{commath}
\usepackage{dcolumn}
\usepackage{xcolor}
\usepackage{orcidlink}
\usepackage{hyperref}
\usepackage{cleveref}
\usepackage{orcidlink}
\usepackage{tensor}
\usepackage{float}
\usepackage{ulem}
\usepackage{longtable}
\usepackage{dsfont}
\usepackage{comment}
\usepackage{tikz} 
\usetikzlibrary{arrows.meta}
\newcommand*{\defeq}{\mathrel{\vcenter{\baselineskip0.5ex \lineskiplimit0pt
                     \hbox{\scriptsize.}\hbox{\scriptsize.}}}
                     =}

\newcommand{\iu}{\mathrm{i}\mkern1mu}
\newcommand{\du}{\mathrm{d}}

\begin{document}
\title{Testing Matter Effects in High-Energy Boson-Star Collisions}
\author{Tamanna Jain}%
 \email{tj317@cam.ac.uk}
\affiliation{%
LPENS, Département de physique, Ecole normale supérieure, Université PSL, Sorbonne Université, Université Paris Cité, CNRS, 75005 Paris
}%
    \affiliation{%
 Department of Applied Mathematics and Theoretical Physics,University of Cambridge, Wilberforce Road CB3 0WA Cambridge, United Kingdom
}%
\author{Daniela Cors}%
 \email{dc889@cam.ac.uk}
    \affiliation{%
 Department of Applied Mathematics and Theoretical Physics,University of Cambridge, Wilberforce Road CB3 0WA Cambridge, United Kingdom
}%
\author{Ulrich Sperhake}%
 \email{us248@cam.ac.uk}
    \affiliation{%
 Department of Applied Mathematics and Theoretical Physics,University of Cambridge, Wilberforce Road CB3 0WA Cambridge, United Kingdom
}%
\date{\today}

\begin{abstract}
We study grazing collisions of two highly boosted, equal-mass boson
stars with velocities $v$ from $0.45c$ to $0.85c$ and varying impact
parameter, and compare them with black-hole binary collisions at
$v=0.45c$, and $v\simeq0.75c$. We find that the number of
gravitational-wave cycles obeys similar logarithmic scaling near
the threshold of immediate merger for both types of binaries. Near
this threshold, the remnant black hole can be highly spinning
($j_f\simeq0.96$), though never extremal Collisions near this impact
parameter also radiate copious amounts of gravitational-wave energy,
in some cases exceeding $30\,\%$ of the total center-of-mass energy.
While the remnant spin and radiated energy approach the black-hole
values for $v\gtrsim0.65c$, boson-star binaries radiate less angular
momentum at all velocities, which increases the maximal realized
remnant spin at $v=0.75c$ from $0.95$ for BHs to $0.96$ for BSs and
from $0.88$ to $0.90$ at $v=0.45c$.
Boson-star collisions can
furthermore result in an ejection of up to $26\%$ of the initial
energy in the form of scalar debris.  At $v=0.45c$, the merger can
form a metastable, hyperdense boson star. Quite remarkably, we find
collisions with repulsive scalar interaction to resemble most closely
the dynamics of black-hole binaries.
\end{abstract}

\maketitle

\section{Introduction}
\label{sec:intro}
Scattering and collision processes, have for over a
century served as an invaluable tool to explore the structure
of objects and their strong-field interaction, both through experiments
and theoretical calculations. From Rutherford's scattering experiments
of charged particles off atoms \cite{Rutherford:1911zz} to the
probing of TeV gravity scenarios in high-energy collisions in
particle colliders
\cite{Antoniadis:1998ig,Cavaglia:2002si,Giddings:2001bu,Aaboud:2017yvp,Sirunyan:2018xwt},
this type of experiment has provided ideal settings to test, refine
or rule out theoretical models of fundamental physics. Even though
the $\mathcal{O}(100)$ gravitational-wave (GW) events observed by
the LIGO-Virgo-KAGRA network of ground-based GW detectors
\cite{LIGOScientific:2026wfs} are ubiquitously compatible with
inspiraling -- rather than scattering or grazing compact binaries
-- scattering calculations play a key role in the source modeling
underlying the interpretation of the observed GW events
\cite{Buonanno:1998gg,Damour:2014afa,Damour:2022ybd,Rettegno:2023ghr,Swain:2024ngs,Buonanno:2024vkx,Damour:2025oys,Long:2025nmj}
and, more recently, have been extended to modified theories of
gravity \cite{Swain:2026dfr,Pardoe:2026tcg}.

Increasing the impact parameter $b$ of a binary configuration (see
the sketch in Fig.~\ref{fig:setup}) provides evolutions ranging
from head-on collisions $(b=0)$ to scattering encounters $(b>b_{\rm
scat})$, where $b_{\rm scat}$ is referred to as the scattering
threshold. Colliding binary black holes (BBHs) can be furthermore
classified in terms of their type of merger by assessing whether
it occurs immediately upon close encounter $(0<b<b^{\ast})$
or is delayed $(b^{\ast}<b<b_{\rm scat})$, where $b^{\ast}$ is known
as the~\textit{threshold of immediate merger} \cite{Pretorius:2007jn}.
A delayed merger occurs when a binary system separates (or zooms
out) after a first close encounter before merging at a second
or later encounter. Upon separating, for $b^{\ast}<b<b_{\rm scat}$,
the binary can orbit several times, exhibiting the
so-called~\textit{zoom-whirl} behaviour, which can be understood
in terms of geodesic motion and post-Newtonian calculations
\cite{Cornish:2003ig,Pretorius:2007jn,Grossman2008,Levin:2008ci},
and has been observed in numerical
simulations~\cite{Pretorius:2007jn,Healy:2009zm,Gold:2012tk}.  This
observation is in line with the overall simiplicity of the GW signals
emitted by astrophysical binaries and the remarkable effectiveness
of its modeling using post-Newtonian and perturbative techniques;
see also Ref.~\cite{Dyer:2026ssw}.

Another example of the remarkable effectiveness of approximative
modeling can be found in the phenomenology observed near the threshold
of immediate merger and its modeling via geodesic analogs. Near
this threshold, the number $N$ of orbital cycles performed by a binary
before merger or scatter follows a
logarithmic scaling law with respect to the parametric distance to
the threshold
\begin{equation}\label{eq:n_scaling}
    N = C - \gamma\ln{\abs{b - b^{\ast}}}.
\end{equation}
Here $C$ is a constant and $\gamma$ is the critical factor corresponding
to the inverse of the Lyapunov exponent of a critical solution
which, in this case, are approximated by unstable orbits of a Kerr
BH with the mass and spin of the remnant.  The scaling law
\eqref{eq:n_scaling} represents how long near-threshold configurations
spend near the critical solution.  Together with the fact that
there is no unique unstable orbit of a Kerr BH, and, hence, there
is a \textit{family of} critical solutions at $b=b^{\ast}$, the
scaling (\ref{eq:n_scaling}) is reminiscent of the type I phenomenology
emerging at the threshold of BH formation.  In type I critical
collapse~\cite{Choptuik:1999gh, Gundlach:2025yje}, there is a family
of unstable stars serving as critical solutions at the threshold,
and the life-time of each critical solution in near-threshold
evolutions follows a logarithmic scaling law similar to
Eq.~\eqref{eq:n_scaling}. In Ref.~\cite{Gundlach:2012aj}, the authors
argue that the solution at $b^{\ast}$ is neither self-similar nor
stationary, and instead its symmetry is captured by the adiabatic,
or slow, evolution ``from a circular geodesic orbit to an adjacent
one under the effect of energy and angular momentum loss". The
authors coined the term ``type Ia'' for this adiabatic
type I critical collapse.

For BH binaries, the emission of GWs through orbital motion
implies that $N$ cannot tend to infinity as $b\rightarrow b^{\ast}$
as Eq.~\eqref{eq:n_scaling} would imply. Nonetheless, simulations
of BBHs close to the threshold of immediate merger have revealed a
behaviour broadly compatible with Eq.~(\ref{eq:n_scaling}) and the
corresponding numerical relativity studies have provided valuable
insight into strong-gravity effects, and, hence, also quantified
the limitation of the geodesic analogy.

Ultra-relativistic BBH grazing collisions also probe the question
whether the entire initial kinetic energy of the binary can be
radiated away through GWs, or, in other words, to what extent
compact-binary collisions can exploit the upper bound implied by
Hawking's area theorem.  Numerical simulations have found that only
up to $14\%$ of the initial energy is radiated away in BBH head-on
collisions~\cite{Sperhake:2008ga, Healy:2015mla, Sperhake:2015siy,
Bozzola:2022uqu}, and up to $35\%$ in grazing collisions of
non-spinning BBHs with Lorentz factor $\gamma_{\rm
L}\leq2.9$~\cite{Shibata:2008rq, Sperhake:2009jz}. Grazing collisions
of spinning BBHs were studied in~\cite{Sperhake:2012me,Healy:2024lhl},
indicating through extrapolation that the absorption of kinetic
energy by the BHs before merger limits the radiated GW energy to
about half of the total mass.  Most recently, ultra-relativistic
BBH grazing collisions up to $\gamma_{\rm L}\simeq5.1$ have quantified
the absorption of strong-field GWs, demonstrating the highly
nonlinear nature of this process \cite{Zhu:2026mhn}. Interestingly,
the impact factor for maximal $E_{\rm rad}/E_{\rm ini}$
coincides with $b_{\rm scat}$ up to $\gamma_{\rm L}\simeq 3.25$.
Beyond that point, however, peak emission no longer occurs
near $b_{\rm scat}$ but increases to significantly higher level for
other impact parameters. This implies that extrapolating finite-boost
results to $\gamma_{\rm L}\rightarrow\infty$ can no longer be
considered reliable, and numerical simulations with higher boosts
will be required to understand how much energy can truly be radiated
away.

Close to the threshold of immediate merger $b^{\ast}$, simulations
of BBH grazing collisions generally agree on observing large
dimensionless spins of the remnant. To the best of our knowledge,
the highest spin reported for non-rotating progenitor BHs is $0.96$
\cite{Sperhake:2009jz}, while remnant spins as large as $0.987$
have been observed for spinning constituents\footnote{In
Ref.~\cite{Smith:2024nwq}, including charge, the authors report a
remnant Kerr-Newmann dimensionless parameter of $0.96-0.97$.}
\cite{Healy:2024lhl}. Although high, these values always remain
below the extremal limit. Assuming cosmic censorship holds,
superextremal singularities are not expected to form.  Recent
work, however, has shown that the situation is rather more subtle
and intriguing as far as exactly extremal objects are concerned.
Following the disproval of the third law of thermodynamics
\cite{Kehle:2022uvc}, Ref.~\cite{Kehle:2024vyt} proved that an
extremal Reissner-Nordstr{\"o}m BH can form at the threshold of gravitational collapse, and
numerical simulations provided evidence for its dynamical formation near the type I
threshold of collapse \cite{East:2025nfb, Gelles:2026bix}. It has,
hence, been conjectured that exactly extremal rotating BHs can form
dynamically with or without critical phenomena. 

Interestingly, even though Ref.~\cite{Zhu:2026mhn} leaves as an
open problem the assessment of dimensionless spins of nonstationary
rotating BHs, the highest remnant dimensionless spins reported in
their work for $\gamma_{\rm L}=5.1$ are lower\footnote{Maximal
dimensionless spins in~\cite{Zhu:2026mhn} can be read in their
Fig.~4 to be below $0.8$ as computed from the equatorial proper
circumference of the apparent horizon, and below $0.4$ from a
quasi-local dynamical horizon measure.} than those obtained with a
lower boost in Ref.~\cite{Sperhake:2009jz}.

According to the \textit{matter-does-not-matter} conjecture
\cite{Choptuik:2009ww,
Rezzolla:2012nr,East:2012mb,Sperhake:2012me,Pretorius:2018lfb},
exotic-compact-object binary dynamics are expected to be dominated
by kinetic energy and, hence, be indistinguishable from BBHs in the
limit $\gamma_{\rm L}\to \infty$.  By the mirror version of this
conjecture matter effects are expected to play a role yielding
different outcomes than those of a BBH collision in the low-boost
regime.  Boson stars (BSs) serve as an ideal proxy for
exotic-compact-objects, and thus particularly suitable to probe the
matter-does-not-matter conjecture. BSs are equilibrium solutions
of the Einstein-Klein-Gordon equations modeling a complex scalar
field minimally coupled to gravity\footnote{We note in passing that
similar configurations have been identified for complex vector,
i.e.~\textit{Proca}, fields \cite{Brito:2015pxa} or multiple scalar
fields \cite{Alcubierre:2018ahf, Choptuik:2019zji}; in this work
we consider single scalar fields only.} \cite{Liebling:2012fv,
Visinelli:2021uve}, Single-scalar-field BSs, henceforth referred
to simply as BSs, cover a broad range of compactness, from zero to
$M/R>0.3$, including stable ultra-compact configurations admitting
light rings \cite{Marks:2025jpt,Evstafyeva:2025mvx}, and have a
mass that scales with the inverse of the scalar field's mass parameter
$\mu$; roughly speaking, $\mu\sim 10^{-10}\,{\rm eV}$ results in
BS masses comparable to $M_{\odot}$.

One of the most prominent matter effects characterizing equal-mass
BS binaries arises from the interference of the two BSs' scalar
fields around merger. Depending on the phase offset $\Phi$, the
scalar overlap results in a positive (negative) interaction potential
for $\Phi\sim 0$ ($\Phi \sim \pi$) which, in turn, leads to an
attractive (repulsive) scalar force \cite{Palenzuela:2006wp}. For
BS-anti BS binaries, in contrast, the phase offset rapidly varies
in time, averaging the scalar interaction out to zero. For
quasi-circular BS binary inspirals, the scalar interaction results
in systematic variation in the steepness of the chirp mass which
can manifest itself in a systematic bias of BS parameter estimation
when using BH approximants \cite{Evstafyeva:2024qvp, Evstafyeva:2026juq}.

In this work, we consider sequences of BS-BS and BH-BH binary
collisions\footnote{Collisions of mixed binaries have been simulated
in Refs.~\cite{Marks:2026xvo, Ning:2026qxs} but so far only for
mild boosts.} parameterized by the impact parameter $b$ to explore
the following: (i) the formation of near-extreme, spinning BHs,
(ii) the scaling of GW cycles near the threshold of immediate merger,
and (iii) the relative strength of gravitational versus scalar
interaction for different collision velocities. The scalar interaction
provides a convenient measure to assess the significance of matter
effects, which are expected to be washed out at high-boost velocities.
In Section~\ref{sec:theory} we introduce the theoretical framework
of our binary configurations and in Section~\ref{Sec:NR} we provide
details of our numerical setup. In Section~\ref{sec:diagnostics}
we list and explain the different diagnostic tools employed to
analyse our simulations, with results provided in Section~\ref{sec:results}
and discussed in Section~\ref{sec:conclusions}.

\textit{Notation}: Throughout this work we use units with $G=1=c$.
In the analysis of BS binaries, we furthermore set $\hbar=1$.

\section{Theory}\label{sec:theory}

The action describing the dynamics of a complex scalar field $\varphi$
minimally coupled to gravity is
\begin{equation}
  \!\!\!S = \int\! \frac{\sqrt{-g}}{2}\left\{ \frac{R}{8\pi}
        -\left[ g^{\mu\nu}\nabla_{\mu}{\bar{\varphi}}
        \nabla_{\nu}\varphi
        +V(|\varphi|)\right]\right\}\du^4x\,,
        \label{eq:action}
\end{equation}
where $R$ is the Ricci scalar, $g$ the determinant of the spacetime
metric $g_{\mu\nu}$, an overbar denotes complex conjugation and
$V(|\varphi|)$ is the scalar-field potential. In this work, we
consider solitonic potentials characterized by the scalar mass $\mu$
(with dimension of inverse length) and a dimensionless parameter
$\sigma_0$,
\begin{equation}
  V(|\varphi|) = \mu^2 |\varphi|^2\left(1
  - \frac{2 |\varphi|^2}{\sigma_0^2}\right)^2\,.
\end{equation}
The coupled Einstein-Klein-Gordon equations governing the BS solutions
are obtained by varying the action \eqref{eq:action}. Stationary
spherically symmetric solutions are obtained with the harmonic
ansatz \cite{Carloni:2019cyo},
\begin{align}
    \varphi (t,r) = A(r) e^{\iu (\epsilon\omega t+ \Phi)}~,
\end{align}
where $A(r)$ is the (real-valued) scalar-field amplitude profile,
$\omega$ is the frequency, and $\Phi$ is an initial phase.  We have
also introduced a parameter $\epsilon = \pm1$ determining the sense
of rotation of the scalar field in the complex plane. By convention,
$\epsilon=1$ defines a BS while $\epsilon = -1$ is an {\it antiboson
star} ($\overline{\text{BS}}$).  Single BS and $\overline{\text{BS}}$
spacetimes are identical except for opposite Noether charge densities.

Our BS solutions depend on the scalar mass $\mu$, which only sets
the scale, and on two dimensionless parameters, which can be chosen
to be $\sigma_0$ and the central scalar-field amplitude $A_{\rm
ctr}$ of an isolated BS, which determine the frequency $\omega$ and
compactness of ground state solutions.  In this work we focus on
BS models with $ \sigma_0=0.2$, and $A_{\rm ctr} = 0.17$. These
choices {\it uniquely} determine our ground-state BS (or
$\overline{\text{BS}}$) solutions, with frequency $\omega = 0.43916
\,\mu$, mass $m=0.713 \, \mu^{-1} $, and contain 99\% of their total
mass $m$  within a radius $r_{99} = 5.58\,m$ $=3.98\,\mu^{-1}$. Our
highly compact -- intermediate between neutron stars (NSs) and BHs
-- objects enable encounters in a regime where gravitational effects
are strong and scalar interactions remain relevant.

For comparison and for quantifying the contribution of scalar
interactions, i.e.~matter effects, we complement our BS simulations
with a set of BBH collisions.  These are vacuum solutions of the
action~\eqref{eq:action} with $\varphi\equiv0$, so that the field
equations reduce to $R_{\mu\nu}=0$.  An isolated, non-spinning BH
is described by the Schwarzschild solution which, by the no-hair
theorem, is uniquely characterized by its Arnowitt-Deser-Misner
(ADM) mass.  In our simulations, we also characterize isolated BHs
in terms of their irreducible mass $m_{\rm irr}=\sqrt{\mathcal{A}/16\pi}$,
where $\mathcal{A}$ is the area of the horizon. In contrast to BSs,
BHs are bounded by an event horizon, possess no internal structure,
and carry no scalar phase or Noether charge. Consequently, the
outcome of an equal-mass, nonspinning BBH collision is fully
determined by the velocity $v$ and the impact parameter $b$, with
the mass $\mu$ setting only the overall scale.

In this work, we consider equal-mass, non-spinning BS and BH binaries
with Lorentz factor $\gamma_{\rm L}=(1-v^2/c^2)^{-1/2}$ and normalize
the impact parameter by the total dynamical mass
\begin{align}\label{eq:Mdyn}
    M_{\rm dyn}=2\gamma{_{\rm L}} m\,,
\end{align}
where $m$ denotes the BS mass or the BH irreducible mass of a single
binary constituent.

\section{Numerical Relativity}
\label{Sec:NR}

We simulate our BS and BH binaries using the \textsc{lean}
code~\cite{Sperhake:2006cy}, which is based on the {\sc cactus
computational toolkit}~\cite{Allen:1999}. The code employs the
moving-puncture gauge~\cite{Baker:2005vv,Campanelli:2005dd}, utilizes
mesh refinement via {\sc carpet}~\cite{Schnetter:2003rb} and computes
apparent horizons with Thornburg's
\textsc{ahfinderdirect}~\cite{Thornburg:1995cp,Thornburg:2003sf}.
For all simulations, we employ Kreiss-Oliger dissipation according
to Eq.~(35) of Ref.~\cite{Radia:2021smk}.  We have experimented
with dissipation parameters $0.3\le \sigma \le 0.5$ and found all
values in this range to provide stable simulations with negligible
impact on the physical diagnostics.

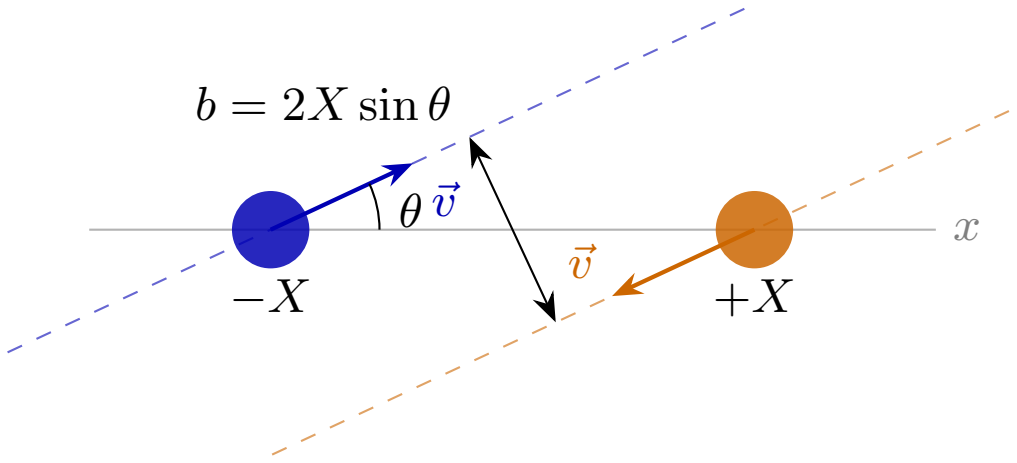
\begin{figure}[t]
\centering
\begin{tikzpicture}[scale=1.6,>={Stealth[length=2mm]}]
  \def\X{1.0}      
  \def\th{25}      
  \def\L{0.65}     
  \draw[gray!60,thin] (-1.75,0) -- (1.75,0) node[right,gray] {$x$};
  
  \draw[blue!70!black,dashed,opacity=0.6] ({-\X-1.2*cos(\th)},{-1.2*sin(\th)})
       -- ({-\X+2.2*cos(\th)},{2.2*sin(\th)});
  \draw[orange!80!black,dashed,opacity=0.6] ({\X-2.2*cos(\th)},{-2.2*sin(\th)})
       -- ({\X+1.2*cos(\th)},{1.2*sin(\th)});

  \fill[blue!70!black,opacity=0.85] (-\X,0) circle (0.16);
  \fill[orange!80!black,opacity=0.85] (\X,0) circle (0.16);
  \node[below=6pt] at (-\X,0) {$-X$};
  \node[below=6pt] at (\X,0) {$+X$};

  \draw[->,thick,blue!70!black] (-\X,0) -- ++(\th:\L)
       node[below right,pos=1] {$\vec v$};
  \draw[->,thick,orange!80!black] (\X,0) -- ++(180+\th:\L)
       node[above left,pos=1] {$\vec v$};
  
  \draw (-\X+0.45,0) arc (0:\th:0.45);
  \node at ({-\X+0.58},0.08) {$\theta$};

  \draw[<->] ({\X*sin(\th)*sin(\th)},{-\X*sin(\th)*cos(\th)})
          -- ({-\X*sin(\th)*sin(\th)},{\X*sin(\th)*cos(\th)})
          node[above left] {$b=2X\sin\theta$};
\end{tikzpicture}
\caption{Initial configuration of our grazing collisions. The two
         compact objects start at $x=\pm X$ and move towards each
         other with velocity $\vec v$ at an angle $\theta$ relative
         to the $x$-axis. The impact parameter $b=2X\sin\theta$ is
         the {shortest distance} between the (dashed) trajectories
         the objects would follow in the absence of gravity.
        }
\label{fig:setup}
\end{figure}

We consider binaries whose constituents start on the $x$-axis at
positions $\pm X$ and move towards each other at an angle $\theta$
relative to the $x$-axis, which defines the impact parameter
$b\defeq2X\sin\theta$; see Fig.~\ref{fig:setup}.  For the comparision
of binaries with different boost velocity, we normalize the impact
parameter by the total dynamical mass $M_{\rm dyn}$ of Eq.~(\ref{eq:Mdyn}).
Further particulars of our computational framework vary with the
type -- BSs or BHs -- of binaries; these are summarized in the
following where we also provide an overview of our families of
binary simulations.

\vspace{0.2cm}
\noindent
\textbf{\textit{Boson stars} --}
For BSs, \textsc{lean} discretizes the Einstein-Klein-Gordon equations
in the conformal and covariant Z4 (CCZ4) formulation~\cite{Alic:2011gg}
using 4th-order finite differencing and a Courant factor $0.4$. Our
computational domain extends to $512\,\mu^{-1}$, using 8 nested
refinement levels with the resolution on the innermost level ranging
from $\Delta x=\mu^{-1}/24$ to $\Delta x=\mu^{-1}/32$.

We consider four distinct one-parameter families of binary systems,
varying the impact parameter $b$ within each family. Each binary
configuration is composed of a primary BS with fixed parameters
($\epsilon=1$, $\Phi=0$), and a secondary with parameters specified
for the four families as follows,
\begin{enumerate}
    \renewcommand{\labelenumi}{(\roman{enumi})}
    \item ($\epsilon=1$, $\Phi=0$), denoted BSBS;
    \item ($\epsilon=1$, $\Phi=\pi/2$), denoted BSBS$^{\frac{\pi}{2}}$;
    \item ($\epsilon=1$, $\Phi=\pi$), denoted BSBS$^\pi$; and
    \item ($\epsilon=-1$, $\Phi=0$), denoted BS$\overline{\text{BS}}$.
\end{enumerate}
The BSs start at $X=\pm 50\,\mu^{-1}$ with initial velocities
$\vec{v}=(\mp v_x,\pm v_y,0)$, so that $b=2Xv_y/|\vec{v}|$. We
simulate all four families for $|\vec{v}|=0.45c$ ($\gamma_{L}=1.120$)
and complement these with additional velocities $|\vec{v}|=0.65c$,
$0.75c$, and $0.85c$ ($\gamma_{L}=1.316, 1.512, 1.898$), only for
the BSBS family.

Initial data {are} constructed using the improved superposition of
two boosted single-BS spacetimes as detailed in Ref.~\cite{Helfer:2021brt}.
The constraint violations inherent to these initial data are reduced
during the subsequent evolution by employing the CCZ4 formulation
with constraint damping parameter $\kappa_1=0.1$ following
Ref.~\cite{Alic:2011gg}.

Unless specified otherwise, dimensionful quantities, including the
coordinate time $t$, are expressed in units of the scalar mass
$\mu$, e.g.~$\hat{t} = \mu\,t$.  Consequently, any dimensionful
diagnostic, such as a time interval, a length or a mass, can be
converted to physical units only once a value of $\mu$ is specified.
In our numerical setup, we set $\mu=1$, and wherever possible, base
our analysis on dimensionless quantities which are independent of
the choice of $\mu$.

\vspace{0.2cm}
\noindent
\textbf{\textit{Black holes --}}
For BHs, \textsc{lean} discretizes the vacuum Einstein equations
in the {Baumgarte-Shapiro-Shibata-Nakamura} (BSSN)
formulation~\cite{Shibata:1995we,Baumgarte:1998te} using 6th-order
finite differencing and a Courant factor of $0.5$. Our computational
domain extends to $440M$ for $v=0.45c$ and about $350M$ for
$v\simeq0.75c$, where $M=2m$ denotes the total rest mass of the
BBH. The grid consists of 8 nested refinement levels with resolution
$\Delta x=M/54$ {($M/124$)} on the innermost level {for $|\vec{v}|=0.45c$
($|\vec{v}|\simeq0.75c$)}. Initial data are of puncture type with
Bowen-York extrinsic curvature~\cite{Brandt:1997tf,Bowen:1980yu},
computed with the \textsc{TwoPunctures} spectral
solver~\cite{Ansorg:2004ds}. Since Bowen-York data are parametrized
by the linear momentum, we specify the BHs by their initial momenta
$\vec{p}=(\mp p_x,\pm p_y,0)$, so that $b=2Xp_y/|\vec{p}|$. The BHs
start at $X=50.01\,M$ with $|\vec{p}|=0.2601858\,M$, corresponding
to $v=0.45c$, so that $p_y=|\vec{p}|\,b/(2X)$. At $v\simeq0.75$ we
compare with sequence 2 of the grazing BBH collisions of
Ref.~\cite{Sperhake:2009jz}.

\vspace{0.2cm}
\noindent
\textbf{\textit{Binary sequences --}}
The parameters of all our simulated sequences, together with the BBH
sequences of~\cite{Sperhake:2009jz}, are summarized in
Table~\ref{tab:sims}.
\begin{table}[t]
  \caption{Binary configuration, velocity $v$, Lorentz factor
           $\gamma{_{\rm L}}=(1-v^2/c^2)^{-1/2}$, the
           normalized ADM
           energy $\hat{E}_{\rm ini}$,  defined as $\mu E_{\rm ini}$ for BS sequences and $E_{\rm ini}/M$ for BHs, and range of impact parameters
           $b/M_{\rm dyn}$ for the sequences considered in this
           work and in~\cite{Sperhake:2009jz}.
          }
  \label{tab:sims}
  \begin{ruledtabular}
  \begin{tabular}{lccccc}
  Binary & $v/c$ & $\gamma{_{\rm L}}$ & $\hat{E}_{\rm ini}$
  & $b/M_{\rm dyn}$ & Ref. \\
  \hline
  BSBS & $0.45$ & 1.120 & 1.5842 & 2.78--5.43 & This work \\
  BSBS$^{\frac{\pi}{2}}$ & $0.45$ & 1.120 & 1.5842 & 2.78--5.01 & This work \\
  BS$\overline{\rm BS}$ & $0.45$ & 1.120 & 1.5842 & 2.78--5.12 & This work \\
  BSBS$^{\pi}$ & $0.45$ & 1.120 & 1.5842 & 2.78--4.94 & This work \\
  BSBS & $0.65$ & 1.316 & 1.8634 & 1.19--3.94 & This work \\
  BSBS & $0.75$ & 1.512 & 2.1430 & 0.66--3.39 & This work \\
  BSBS & $0.85$ & 1.898 & 2.6958 & 2.09--2.98 & This work \\
  BBH & $0.45$ & 1.120 & 1.1149 & 2.80--5.08 & This work \\
  BBH & $\simeq0.75$ & 1.518 & 1.5223 & 1.82--3.28 & seq.~2 of
  \cite{Sperhake:2009jz} \\
  \end{tabular}
  \end{ruledtabular}
\end{table}

\vspace{0.2cm}
\noindent
\textbf{\textit{Numerical uncertainties --}}
We calibrate the accuracy of our simulations for the BSBS binary
configuration with $v=0.75c$ and impact parameter $b=3.339\,M_{\rm
dyn}$, marginally above the threshold $b^{\ast}=3.299\,M_{\rm dyn}$ for
this sequence; cf.~Table \ref{tab:summary}. This configuration
leaves a remnant with dimensionless spin $0.703$ and leads to a
radiated GW energy and angular momentum close to the maximum of its
family.  We simulate this configurations using resolutions $\mu
\Delta x =1/32$, $1/40$ and $1/48$. We observe convergence close
to 2nd order in the total radiated energy $E_{\rm rad}$, the radiated
angular momentum $J_{\rm rad}$ and the remnant's final spin $j_{\rm
fin}$. Using second-order Richardson extrapolation, we estimate the
uncertainty in $E_{\rm rad}$ and $J_{\rm rad}$ as $5\,\%$ ($3.1\,\%$,
$2.2\,\%$) for low (medium, high) resolution.  The error in the
final spin is smaller, $1\,\%$, $0.7\,\%$, $0.5\,\%$ for low, medium
and high resolution. The uncertainty due to the extraction of the
GW signal at finite radius is assessed by extrapolating $E_{\rm
rad}$ and $J_{\rm rad}$ to infinity.  This yields an uncertainty
of about $3\,\%$ independently of the resolution, and, via quadratic
error propagation, a total error budget in the radiated quantities
of $6\,\%$ for our standard resolution $\mu \Delta x = 1/32$. We
regard this as a highly conservative estimate because the uncertainties
due to resolution and finite radius are opposite in sign and largely
cancel each other; furthermore, the chosen configuration is one of
the most challenging binaries in our study. These uncertainty
estimates are very similar to those reported for the BH collisions
with moderate boost ($v=0.75c$) in
Refs.~\cite{Sperhake:2008ga,Sperhake:2009jz}.

\section{Diagnostics}
\label{sec:diagnostics}

We analyze our BH and BS binary simulations using a combination of
diagnostics based on the extracted GW signal, the apparent-horizon
data and the BSs' scalar field. For the GW signal, we follow standard
practice and compute the Newman-Penrose scalar $\Psi_4$, defined
in terms of a projection of the Weyl tensor $C_{abcd}$ as given in
Eq.~(29) in Ref.~\cite{Brugmann:2008zz}, on a finite set of extraction
spheres of constant coordinate radius $R_{\rm ext}$. The Newman-Penrose
scalar is decomposed into multipoles of index $(\ell,m)$ defined
by
\begin{equation}
    \Psi_4^{(\ell,m)} =
    \int_{\Omega} \Psi_4 \overline{Y_{\ell m}^{-2}} \du \Omega \defeq
    \int_0^{2\pi}\int_0^{\pi}
    \Psi_4\,\overline{Y_{\ell m}^{-2}}\sin\theta\,\du\theta\du \phi\,,
    \nonumber
\end{equation}
where $Y_{\ell m}^{-2}$ are the spherical harmonics of spin weight
$s=-2$ and an overbar denotes the complex conjugate.  The energy
$E_{\rm rad}$ and angular momentum $J_{\rm rad}$ -- whose only
non-vanishing component is in the $z$ direction -- contained in the
GW signal are then computed from 

\begin{eqnarray}
    \frac{\du E_{\rm rad}}{\du t} &=&
    \lim_{r\to \infty}\frac{r^2}{16\pi}\int_{\Omega}
    \left| \int_{-\infty}^t \Psi_4\,\du \tilde{t}\right|^2\du \Omega\,,
    \label{eq:dEdt}
    \\[5pt]
    \frac{\du J_{\rm rad}}{\du t} &=&
    -\lim_{r\to \infty}\frac{r^2}{16\pi}\mathsf{Re}
    \left[
    \int_{\Omega}\left( \partial_{\phi}\int_{-\infty}^t
    \Psi_4 \du\tilde{t}\right)\right.
    \nonumber
    \\[5pt]
    && \left.\hspace{1.0cm}\times
    \left(\int_{-\infty}^t
    \int_{-\infty}^{\hat{t}}\overline{\Psi}_4\du \tilde{t}\du \hat{t}\right)
    \du \Omega
    \right]
    \,.
    \label{eq:dJzdt}
\end{eqnarray}
The radiated GW energy can furthermore be decomposed into individual
contributions due to fixed values of $\ell$,
\begin{equation}
    \frac{\du E_{\ell}}{\du t}
    = \lim_{r\to\infty} \frac{r^2}{16}
    \sum_{m=-\ell}^\ell \left|
    \int_{-\infty}^t \Psi_4^{(l,m)} \du \tilde{t}
    \right|^2\,.
\end{equation}
For further details on the extraction of GWs, see Sec.~III A in
Ref.~\cite{Brugmann:2008zz}.

We complement the GW information with apparent-horizon (AH) data
for the merger remnants and in the case of BH collisions, the
progenitors.  For BHs perturbatively close to the Kerr solution,
the AH area $A$ and equatorial circumference $\ell_{\rm e}$ enable
us to compute the dimensionless spin \cite{Sperhake:2009jz}
\begin{equation}
    j_{\rm fin} = \sqrt{1-\left(\frac{2\pi A}{\ell_{\rm e}^2}-1\right)^2}\,,
    \label{eq:jfin}
\end{equation}
and the Christodoulou mass \cite{Christodoulou:1970wf}
\begin{equation}\label{eq:mChris}
    M_{\rm Chr}^2 = M_{\rm irr}^2 + \frac{S^2}{4M_{\rm irr}^2}\,,
\end{equation}
where $M_{\rm irr} \defeq \sqrt{A/(16\pi)}$ is the irreducible mass
and $S=M_{\rm Chr}^2j_{\rm fin}$ the BH spin. Some studies have
additionally considered dimensionless spin measures from quasi-normal-mode
computation, assuming a Killing vector field, or using angular
momentum balance arguments. The latter estimate cannot be used
without further assumptions for our BS simulations because of an
additional energy sink in the form of ejected scalar matter. We
leave an analysis using these alternative spin measures to future
work.

In addition to the rather standard diagnostics for GW emission and
final spin, we compute several additional quantities to analyze our
sequences of binaries. These quantities and their calculation are
discussed in the following subsections.

\subsection{Number of gravitational-wave cycles}
\label{subsec:ngw_est}
The number of orbital cycles $N$ appearing in Eq.~\eqref{eq:n_scaling},
when computed as $N_{\rm orbit}$ from the trajectories of the binary
components, is a gauge-dependent assessment.  We therefore derive
an alternative measure for the number of cycles using the gravitational
waveform.  Specifically, we compute this measure $N_{\rm GW}$ from
$\Psi^{(2,2)}_4$, the $(\ell, m)=(2,2)$ mode of the Weyl scalar.
Writing
\begin{align*}
    \Psi^{(2,2)}_4 (t)= A_{\Psi}(t) e^{\iu \phi}(t) = x(t) + \iu y(t),
\end{align*}
the phase $\phi(t)$ is determined by $\Psi^{(2,2)}_4(t)$ only modulo
$2\pi$. We therefore compute the wrapped phase as
$\tilde{\phi}(t)=\operatorname{atan2}\big(y(t),x(t)\big) \bmod 2\pi
\in [0,2\pi) $ and reconstruct the unwrapped continuous phase as
\begin{align}
    \phi(t) = \tilde{\phi}(t) + \mathcal{N}(t)2\pi, \qquad \mathcal{N}(t)
    \in \mathds{Z},
    \label{eq:phase_ngw}
\end{align}
where $\mathcal{N}(t)$ is the net number of completed $2\pi$ wraps
of $\tilde{\phi}$ up to time $t$. We determine $\mathcal{N}(t)$ by
requiring $\phi$ to be continuous, which for our discrete output
means that we assume $\phi$ changes by less than $\pi$ between
consecutive times. The number of GW cycles between times $t_0$ and
$t_f$ is then given by
\begin{align}
     N_{\rm GW} = \frac{1}{2\pi} \left[\phi(t_f)-\phi(t_0)\right].
     \label{eq:n_gw}
\end{align}
Note that $N_{\rm GW}$ thus obtained is, by construction, a
dimensionless quantity and, therefore, independent of the overall
scale of the binary.  Since different regions of the waveform capture
information from different stages of the binary evolution, our cycle
counting should stop at an appropriate time representing either
the formation of a merger remnant or the unambiguous separation of
the binary members in a scattering configuration. In order to obtain
such a measure representing mainly the binary's orbital motion,
we follow the criteria presented in Ref.~\cite{Sperhake:2009jz},
where $N_{\rm GW}$ is counted ``until the time when the $\ell=2$
mode luminosity drops below 1/2 of its peak". Bearing in mind
that the $\ell=2$ radiation is dominated by the $(2,2)$ and $(2,-2)$
multipoles and these are symmetric for our nonspinning, equal-mass
binaries, we compute the luminosity flux $F^{(2,2)}$ as
\begin{equation}\label{eq:flux}
    F^{(2,2)} = \frac{R_{\rm ext}^2}{16\pi}\abs{\int_{t_0}^{t}{\Psi^{(2,2)}_4
    d\tilde{t}}}^2..
\end{equation}
Defining $t_{\text{max}}= t\big[\text{max}(F^{(2,2)})\big]$, we
stop counting $N_{\rm GW}$ at coordinate time
$t_f=t\big[\text{max}(F^{(2,2)})/2)\big]>t_{\rm max}$.

The starting time for computing $N_{\rm GW}$ is set to $\mu t_0 \in
[150, 200])$ 
to exclude from
our analysis the spurious radiation contained in the initial data
; for all simulations, this value
is well below the time where any significant physical dynamics
become visible in the waveform.

As pointed out in Ref.~\cite{Sperhake:2009jz}, the orbital motion
is related to the GW cycles by $N_{\rm orbit}= N_{\rm GW}/2$ for
BH binaries. Some BS mergers, however, can radiate a nonnegligible
number of GW cycles
during a prolonged merger phase which we interpret as the formation of a hyperde+nse BS; cf.~Sec.~\ref{subsec:hypdstar}. GW cycles
radiated during this episode no longer represent orbital motion.

\subsection{Critical parameters}
\label{subsec:critb}
Once we have obtained the number of GW cycles for each binary
of a specific family of binaries, we estimate the threshold of
immediate merger $b^{\ast}$ assuming the relation \eqref{eq:n_scaling}
holds. This also justifies referring to the
threshold of immediate merger $b^{\ast}$ alternatively as the \textit{critical
threshold}. {Whether this threshold still corresponds
to the separatrix between prompt and delayed merger, as it does in
for the BBH case, is be discussed in Sec.~\ref{sec:conclusions} below.

{The first step in our determination of $b^{\ast}$ is the identification
of suitable initial guesses for the eventual fitting procedure.
For this purpose, we consider several criteria.} From
Eq.~\eqref{eq:n_scaling}, the natural choice is to consider the
impact parameter corresponding to the maximal $N_{\rm GW}(b)$, which
we compute through different methods of interpolation. As alternative
initial guesses, we use the $b$ values corresponding to the peak
of $j_{\rm fin}$ as defined in Eq.~\eqref{eq:jfin}, as well as those
corresponding to maximal {$E_{\rm rad}$} and {$J_{\rm rad}$} as
defined in Eqs.~\eqref{eq:dEdt} and \eqref{eq:dJzdt}. We then
construct a set of evenly-spaced candidate values for $b^{\ast}$,
which we label $\tilde{b}_k$, and  cover a region containing the initial guesses from all different criteria.

In its close neighborhood, $b^{\ast}$ acts like a mirror: $N_{\rm
GW}(b)$ should peak at $b^{\ast}$, growing towards it both from
above and below. For a fixed $\bar{b}_k$, we therefore classify our
data points $N_{\rm GW}(b_i)$ 
as \textit{subcritical} (\textit{supercritical}) when $b_i<\tilde{b}_k$
($b_i>\tilde{b}_k$).

Next, we treat each $\bar{b}_k$ as an initial guess for $b^{\ast}$,
and perform a minimum $\chi^2$ fit for the functions
\begin{align}\label{eq:n_scaling_fit}
    N_{\text{GW, sub}} &= C_{\rm sub}
    - \gamma_{\rm sub}\ln{\abs{b - \tilde{b}_k}},\,\text{for }b<\tilde{b}_k
    \nonumber \\
    N_{\text{GW, sup}} &= C_{\rm sup}
    - \gamma_{\rm sup}\ln{\abs{b - \tilde{b}_k}},\, \text{for }b>\tilde{b}_k\,.
\end{align}
We then choose the set {($b^{\ast}=\tilde{b}_k, C_{\rm sub},
C_{\rm sup}, \gamma_{\rm sub}, \gamma_{\rm sup}$)} to be the one
that minimizes $\chi^2_{\rm sub}+\chi^2_{\rm sup}$.

{To summarize, the need for this seemingly complicated fitting
procedure arises from the fact that a significant change in the
current guess value for $b^{\ast}$ may move data points from the sub- to
the super-critical group or vice versa; this can result in large
variations of $\chi^2$ which substantially degrades the convergence
of the fitting procedure. Instead, we determine a relevant $b$
range by computing guess values for $b^{\ast}$ using different criteria.
We next construct a grid of $\tilde{b}_k$ values which do \textit{not}
change during the fitting process. For each $\tilde{b}_k$, we perform
a fit and simply select that $\tilde{b}_k$ value with smallest
$\chi^2$ as the best estimate of $b^{\ast}$.{Our interest in remnant diagnostics and hyperdense-star formation has lead us to work with more sub- than super-critical runs in some cases, easily resulting in an overshoot of $b^\ast$ towards higher values. Hence, considering the sum of both sub and super $\chi^2$ seemed the fairest approach.} Note that this procedure
is computationally rather cheap, so that we can use many $\tilde{b}_k$
and thus reduce the associated discretization uncertainty to
negligible level. In practice, we use {$\tilde{b}_k$ values separated by $0.02$, the range depends on how far the physically-motivated guesses are}.}

\subsection{Identification of hyperdense stars}
\label{subsec:hypdstar}
When the two stars merge, they need not form a BH immediately. We
therefore distinguish between a prompt or delayed \textit{collapse},
which is different from prompt or delayed \textit{merger} discussed
above. In a delayed collapse, the merger first produces a metastable,
hypermassive BS, supported against gravitational collapse by its
residual angular momentum. {Once a sufficient amount of angular momentum
is shed, either through GWs or ejection of scalar debris,
the hypermassive BS}
collapses to a BH.
{Note that this phenomenon differs from the extremely long-lived
merger remnants obtained from collisions of less compact initial BSs
\cite{Palenzuela:2006wp,Atteneder:2023pge}. In our case, the progenitor
BSs are sufficiently compact to merge into a BH and are merely
temporarily stopped from doing so by the excess angular momentum
they carry.}
{The formation of centrifugally supported hypermassive stars
in some of our collisions is} the BS analogue of the prompt-versus-delayed
classification of binary NS
mergers~\cite{Baumgarte:1999cq,Shibata2006,Baiotti:2008ra,Bauswein:2013jpa}.
Since BSs have no horizon, the first appearance of a common AH at
time $t_{\rm AH}$ sets an upper limit for the time when a BH
eventually forms. {$t_{\rm AH}$ is merely an upper limit because
the AH may not be numerically detected upon first formation.}

{We define the merger time $t_{\rm mrg}$ as the time when the two maxima of
$|\varphi|$, marking the individual BS centres, coincide. For BBHs,
we use the puncture trajectories instead.}
{A natural first criterion for a delayed collapse is $t_{\rm mrg}<t_{\rm AH}$, i.e.~the two objects merge before the
  common AH forms. If $t_{\rm AH}<t_{\rm mrg}$, the common AH encloses the two objects before they merger; for BSs, this implies that the AH engulfs the bulk of the matter before the stars can engage in complicated merger dynamics.}

The condition $t_{\rm mrg}<t_{\rm AH}$ is necessary but not sufficient to identify delayed collapse (hyperdense star formation): small differences between these two times may merely reflect a delay in detecting AH or a short-lived blob of scalar matter that collapses before forming as a metastable star, and both the times are gauge-dependent. We therefore consider a third time, $t_{\rm peak}$, the time at which the GW amplitude peaks, which represents the strongest gravitational interaction and, being derived from $\Psi_4$, is gauge invariant. 
For the identification of a hyperdense BS, we require, in
addition to $t_{\rm mrg}<t_{\rm AH}$, that $t_{\rm peak}<t_{\rm AH}$. Among these cases, if $t_{\rm mrg}<t_{\rm peak}<t_{\rm AH}$, the interval $t_{\rm AH}-t_{\rm peak}$ directly measures the survival of the merged
object. If instead $t_{\rm peak}<t_{\rm mrg}<t_{\rm AH}$, the stars typically overlap at the GW peak, although the maxima of the scalar-field amplitudes have not yet coincided, and $t_{\rm AH}-t_{\rm peak}$ remains an appropriate measure of the delayed collapse.\footnote{In principle, the ordering $t_{\rm peak}<t_{\rm mrg}<t_{\rm AH}$ could also arise from binary that temporarily separates after having realized a peak
in the GW amplitude during a close encounter; such binaries could
accumulate additional GW cycles after $t_{\rm peak}$ even though
they evidently would not form a hypermassive star; we find no indication of such cases in our BS sequences.}

In order to quantify the delayed collapse by a scale independent measure of the interval $t_{\rm AH}-t_{\rm peak}$,
we compute the number of GW cycles accumulated between $t_{\rm peak}$, and the time of first
AH detection, $t_{\rm AH}$, using Eq.~\ref{eq:n_gw} with $t_0=t_{\rm peak}$ and $t_f=t_{\rm
AH}$,
\begin{equation}
  N_{\rm GW}^{\rm coll} = \frac{1}{2\pi}
  \left[\phi(t_{\rm AH})-\phi(t_{\rm peak})\right]
  \label{eq:N_cycle}
\end{equation}
where the phase $\phi$ of the dominant $(2,2)$ GW mutipole calculated
according to Eq.~\eqref{eq:phase_ngw}.

We then classify the remnant as a transient, hypermassive BS, if the following two
conditions are satisfied:
\begin{enumerate}
  \item $t_{\rm AH}>t_{\rm mrg}$, i.e.~the two objects merge before the common AH forms; and
  \item $N_{\rm GW}^{\rm coll}>1$, i.e.~the common AH forms more than one
  GW cycle after the peak of the GW signal.
\end{enumerate}
{Note that cases with $t_{\rm peak}>t_{\rm AH}$ yield $N_{\rm GW}^{\rm coll}<0$ and thus are automatically excluded by second criterion, $N_{\rm GW}^{\rm coll}>1$.} Any merger that fails to meet at least one of these conditions, is
classified as a prompt collapse.

In practice, an independent validation of our classification of
hypermassive BSs is facilitated by analyzing the individual BS's
central scalar-field amplitude which we illustrate for two example
cases in Fig.~\ref{fig:scalarAmp}. This scalar-field diagnostic,
however, can become unreliable when the BSs overlap and their
individual central positions may no longer be well defined.  For
this reason, we use the scalar-field amplitude as a sanity check
but not a base criterion.

\subsection{Scalar matter outside the remnant}
\label{subsec:Mej}
Once a common AH has formed, we can write the energy budget of the
collision as follows,
\begin{equation}
  E_{\rm ini} = M_{\rm Chr} + E_{\rm rad} + M_{\rm ej}\,,
\end{equation}

where $E_{\rm ini}$ is the ADM mass computed from the initial data,
$E_{\rm rad}$ the energy radiated in GWs~as defined in Eq.~\eqref{eq:dEdt},
and $M_{\rm Chr}$ is the Christodoulou mass of the remnant BH as
defined in Eq.~\eqref{eq:mChris}. We therefore define
\begin{equation}
  M_{\rm ej} \equiv E_{\rm ini}-\left(M_{\rm Chr}+E_{\rm rad}\right)~,
\end{equation}
as the mass-energy that is neither accreted by the BH nor radiated in GWs.
For BS binaries, $M_{\rm ej}$ measures the scalar matter that remains
outside the horizon, either bound to the BH or ejected. For BBHs,
$M_{\rm ej}$ vanishes by definition, such that its numerical value
in BBH simulations serves as a consistency check of the numerical
simulation rather than a physical diagnostic.

\section{Results}
\label{sec:results}
\begin{figure*}[p]
  \centering
  \includegraphics[width=0.9\textwidth]{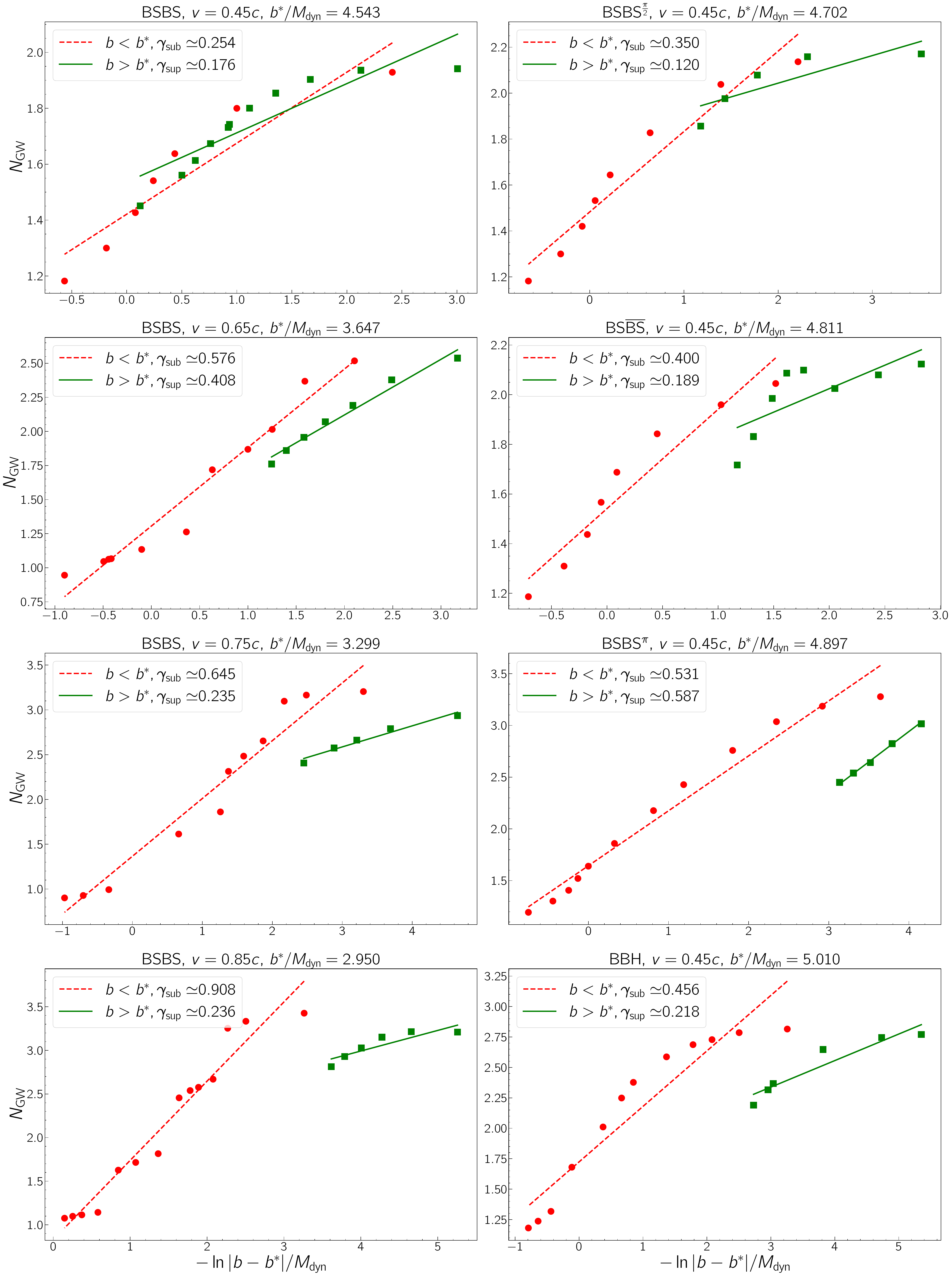}
  \caption{The number of GW cycles $N_{\rm GW}$ as a function of
           $-\ln(|b-b^\ast|/M_{\rm dyn})$ for the subcritical
           ($b<b^\ast$, red, circles, dashed) and supercritical
           ($b>b^\ast$, green, squares, solid) branches. Left:
           in-phase BSBS binaries at $v=0.45c$, $0.65c$, $0.75c$
           and $0.85c$.  Right: BSBS$^{\frac{\pi}{2}}$, BS$\overline{\rm
           BS}$ and BSBS$^{\pi}$ binaries and the BBH at $v=0.45c$.
          }
  \label{fig:ngw}
\end{figure*}
The key data of all sequences are summarized in Table~\ref{tab:summary}.
We begin the detailed discussion of our
results with the impact parameter labeling the threshold of immediate
merger~{$b^{\ast}$} for each sequence, which also serves as a common
reference for all other diagnostics.

\begin{table*}[t]
  \caption{Summary of the key results of our diagnostics extracted
           from NR simulation for each sequence of Table~\ref{tab:sims}.
           We list the threshold of immediate merger $b^\ast$, the
           critical exponents $\gamma_{\rm sub}$ and $\gamma_{\rm
           sup}$, the maximal remnant spin $j_f^{\rm AH}$, the
           maximal radiated energy $E_{\rm rad}$ and angular momentum
           $J_{\rm rad}$, the maximal ejected mass-energy $M_{\rm ej}$,
           and a flag indicating whether a hyperdense remnant has
           formed for at least one member of the sequence. For the
           maximal spin, radiated energy, radiated angular momentum,
           and ejected matter, we report in parentheses the impact
           parameter $b$ where the maximum is realized. 
           }
  \label{tab:summary}
  \begin{ruledtabular}
  \begin{tabular}{lccccccccc}
  Binary & $v/c$ & $b^\ast/M_{\rm dyn}$ & $\gamma_{\rm sub}$ & $\gamma_{\rm sup}+$
  & $\max j_f^{\rm AH}$ & $\max E_{\rm rad}/E_{\rm ini}$ & $\max J_{\rm rad}/J_{+\rm ini}$
  & $\max M_{\rm ej}/E_{\rm ini}$ & Hyperdense \\
  \hline
  BSBS & $0.45$ & 4.543 & 0.254 & 0.176 & 0.897 (4.73) & 0.080 (5.43) & 0.311 (5+.43) & 0.216 (5.15) & yes \\
  BSBS$^{\frac{\pi}{2}}$ & $0.45$ & 4.702 & 0.350 & 0.120 & 0.886 (4.73) & 0.097+ (5.01) & 0.369 (5.01) & 0.104 (4.94) & no \\
  BS$\overline{\rm BS}$ & $0.45$ & 4.811 & 0.400 & 0.189 & 0.887 (4.59) & 0.100 +(5.12) & 0.377 (5.12) & 0.163 (5.12) & yes \\
  BSBS$^{\pi}$ & $0.45$ & 4.897 & 0.531 & 0.587 & 0.878 (4.59) & 0.138 (4.90) & +0.502 (4.94) & 0.010 (4.80) & no \\
  BSBS & $0.65$ & 3.647 & 0.576 & 0.408 & 0.946 (3.44) & 0.161 (3.69) & 0.423 (3+.69) & 0.256 (3.85) & no \\
  BSBS & $0.75$ & 3.299 & 0.645 & 0.235 & 0.960 (3.10) & 0.261 (3.35) & 0.576 (3+.35) & 0.164 (3.39) & no \\
  BSBS & $0.85$ & 2.950 & 0.908 & 0.236 & 0.964 (2.80) & 0.341 (2.97) & 0.691 (2+.97) & 0.224 (2.98) & no \\
  BBH & $0.45$ & 5.010 & 0.456 & 0.218 & 0.876 (4.58) & 0.160 (5.03) & 0.577 (5.+08) & - & no \\
  BBH (seq.~2) & $\simeq0.75$ & 3.136 & 0.608 & 0.525 & 0.953 (3.04) & 0.301 (3.+25) & 0.685 (3.28) & -- & -- \\
  \end{tabular}
  \end{ruledtabular}
\end{table*}

\subsection{Threshold of immediate merger and number of GW cycles}
\label{sec:res_ngw}
We determine the threshold of immediate merger for each sequence
following the procedure described in
Secs.~\ref{subsec:ngw_est}--\ref{subsec:critb}.  The results are
shown in Fig.~\ref{fig:ngw}, where we display the number $N_{\rm
GW}$ of GW cycles  as a function of $-\ln|b-b^\ast|$ for the
subcritical ($b<b^\ast$) and supercritical ($b>b^\ast$) branches.
{In the neighbourhood of the threshold value,} both branches are
well described by the logarithmic scaling of Eq.~(\ref{eq:n_scaling})
for all our sequences.  The critical exponents $\gamma_{\rm sub}$
and $\gamma_{\rm sup}$ {are} given by the slopes of the fits to the
subcritical and supercritical branches, respectively. The values
of $b^\ast$, $\gamma_{\rm sub}$ and $\gamma_{\rm sup}$ for each
sequence are summarised in Table~\ref{tab:summary}.  We thus obtain
our first result: like BH binaries, BS binaries possess a
well-defined~critical threshold.  {Even though our data are
well described by the scaling law (\ref{eq:n_scaling}),} the different
$\gamma$ values raise the intriguing question whether they correspond
to different unstable geodesic orbits. To answer that question,
however, we would have to deduce the orbit's radius from trajectory
evolutions for which we currently have no reliable estimate, so
that we leave this investigation for future work.

In the left panels of Fig.~\ref{fig:ngw}, we display the scaling
laws for BSBS binaries at $v=0.45c\,,0.65c\,,0.75c\,,0.85c$. As
expected, {and also listed explicitly} in Table.~\ref{tab:summary},
the threshold $b^{\ast}/M_{\rm dyn}$ decreases with increasing boost
velocity, in complete analogy to the behaviour of
BBHs~\cite{Sperhake:2009jz}. This can be understood by using the
geodesic analogue and considering the centrifugal barrier in the
effective potential. Within
a sequence, i.e.~for a fixed binary configuration and velocity $v$,
all binaries start with the same ADM energy $E_{\rm ini}$, whereas
their angular momentum, and hence the height of the effective
potential's centrifugal barrier, increases with the impact parameter
$b$. For small $b$, $E_{\rm ini}$ is sufficient to exceed the
barrier, resulting in an immediate merger. 
In this analogue, the exact critical point $b=b^\ast$ corresponds to the top of the effective potential
barrier, where the binary would whirl indefinitely. In practice, our discrete sequences of numerical simulations can only approach $b^\ast$, not sample 
it exactly. As $b$ approaches $b^\ast$, $E_{\rm ini}$ lies closer to the top of the barrier, so that the binary whirls for a limited time 
before either plunging ($b<b^{\ast}$) or separating after its first encounter ($b>b^\ast$). This is because, for $b<b^{\ast}$, the angular momentum is small enough for the potential barrier to lie below $E_{\rm ini}$, so that the binary plunges. For $b>b^{\ast}$, the potential barrier exceeds $E_{\rm ini}$, causing the binary to separate upon first encounter. As the {initial boost} velocity {is} increase{d},
both the {initial} energy and angular momentum grow. Since, at higher initial velocities $v$, angular
momentum grows faster with $b$ relative to the energy, the top of the barrier reaches $E_{\rm ini}$ already at small impact parameters, so that $b^\ast$ decreases with increasing velocity.

{This effective potential picture has two limitations. First, due to the GW emission, even a binary at exactly $b=b^\ast$ would not whirl indefinitely, but only a finite number of cycles; according to the dynamical-systems picture suggested in
Refs.~\cite{Pretorius:2007jn,Gundlach:2012aj}, the critical solution instead consists of an adiabatic evolution following a sequence of unstable geodesic orbits.  Second, for $b^{\ast}<b<b_{\rm scat}$, the binaries separate after their first encounter but merge later, once they have radiated enough energy and angular momentum during the zoom-whirl phase; this zoomwhirl (delayed merger) behaviour is not captured by this effective potential analogue.  }

We display the scaling of $N_{\rm GW}$ as a function of the parametric
deviation $-\ln|b-b^\ast|$ for different BS configurations and BBHs
at $v=0.45c$ in the right column of Fig.~\ref{fig:ngw}.  Here, all
binaries start with the same initial energy and, at a given impact
parameter, the same angular momentum. The differences in the threshold
must therefore originate from the effective potential itself, which
for BS binaries includes, in addition to the centrifugal, gravitational
and tidal terms, a short-range scalar interaction~\cite{Damour:2025oys,
Damour:2026asn}.  For a given BS model, this interaction (at  leading
order) scales with the cosine of the relative phase of the two
stars, $\Delta E\propto E_0 \cos((1-\epsilon)\omega t -\Delta\Phi)$,
and decreases with {increasing} 
velocity~{(see Eq.(15) of Ref.~\cite{Damour:2025oys})}.
In particular, it is attractive for in-phase binaries ($\Delta\Phi=0$)
and repulsive for BSBS$^{\pi}$ binaries ($\Delta\Phi=\pi$). In the point particle picture, an attractive scalar interaction results in a smaller barrier of the effective potential than a repulsive one. One
would therefore expect the threshold
$b^\ast$ to decrease with increasing phase offset, i.e.~to be largest
for the in-phase binary. Our numerical results, however, show the
opposite: $b^\ast$ increases with $\Delta\Phi$. Furthermore, we
obtain for all BS sequences a smaller $b^\ast$ than for the BBH
case and, among the BS sequences, the largest $b^{\ast}$ is realized for
the BSBS$^\pi$ family whose $b^{\ast}$ is closest to the BBH value.

This result suggests that {other} matter effects{, for example }due to the BSs' finite
extent {are at play, which are not captured by the \textit{heuristic}
effective potential description. Our results are indeed suggestive
of such matter effects: near the threshold, the BSBS in-phase binaries
merge into a single object well before the GW signal peaks and a
common AH forms,} $t_{\rm mrg}<t_{\rm peak}\simeq t_{\rm AH}${, indicating the formation of a hyperdense star (see Sec.~\ref{sec:res_hyperdense})}. For
the BSBS$^{\frac{\pi}{2}}$ and BSBS$^{\pi}$ binaries, {in
contrast}, the merger occurs later. 
For the in-phase binary, {our definition of} $N_{\rm GW}$ therefore
{also takes} into account {some} GW cycles generated by the
transient hyperdense star formed at merger. {Despite the indications of these 
additional matter effects, however, we do not currently
have a clear explanation of why $b^{\ast}$ increases with phase offset; the nonlinear interplay between gravity and scalar field may well be the root of these unexpected results.}

\subsection{Remnant spin}
\label{sec:res_spin}
%
\begin{figure*}[t]
  \centering
  \includegraphics[width=0.49\textwidth]{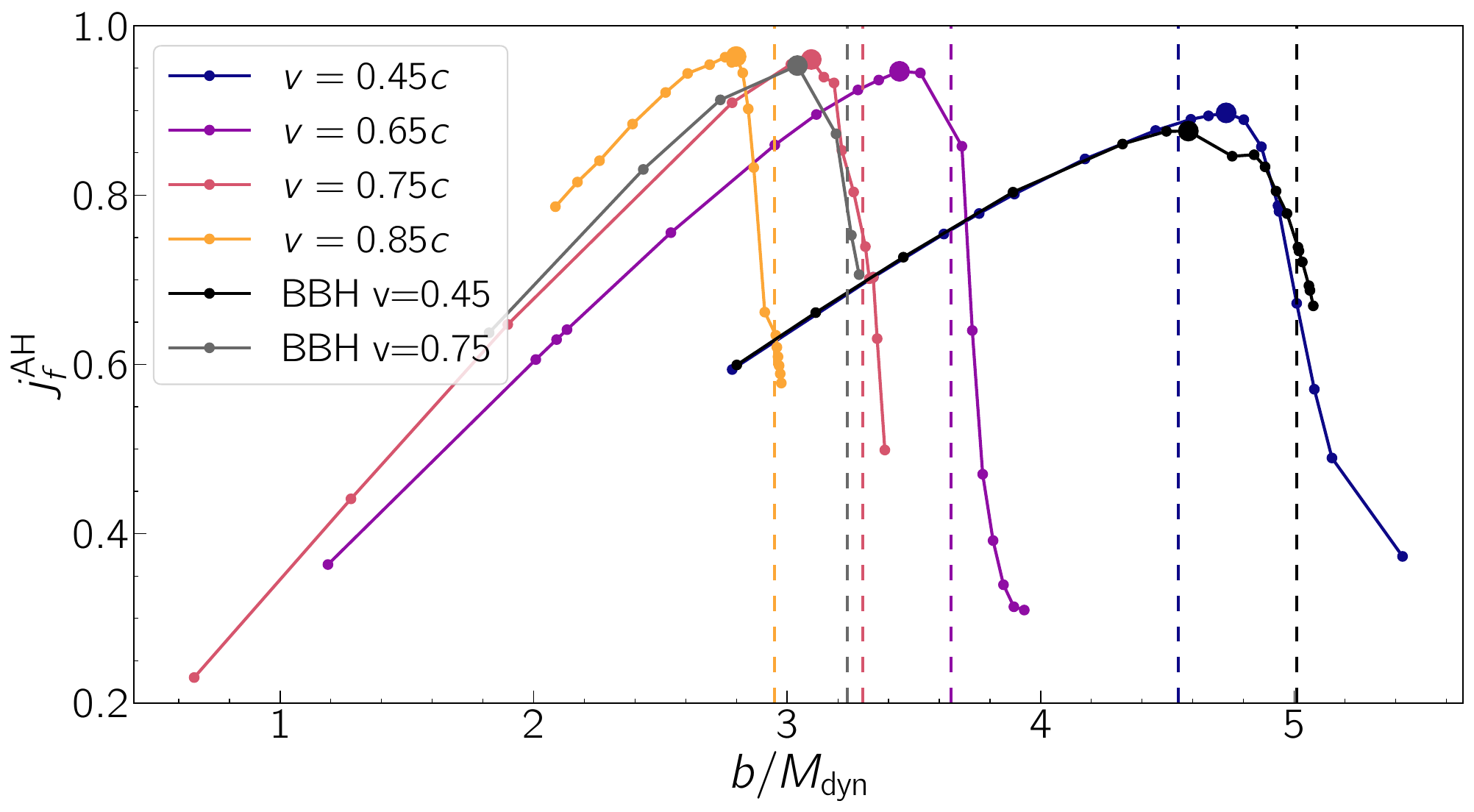}\hfill
  \includegraphics[width=0.49\textwidth]{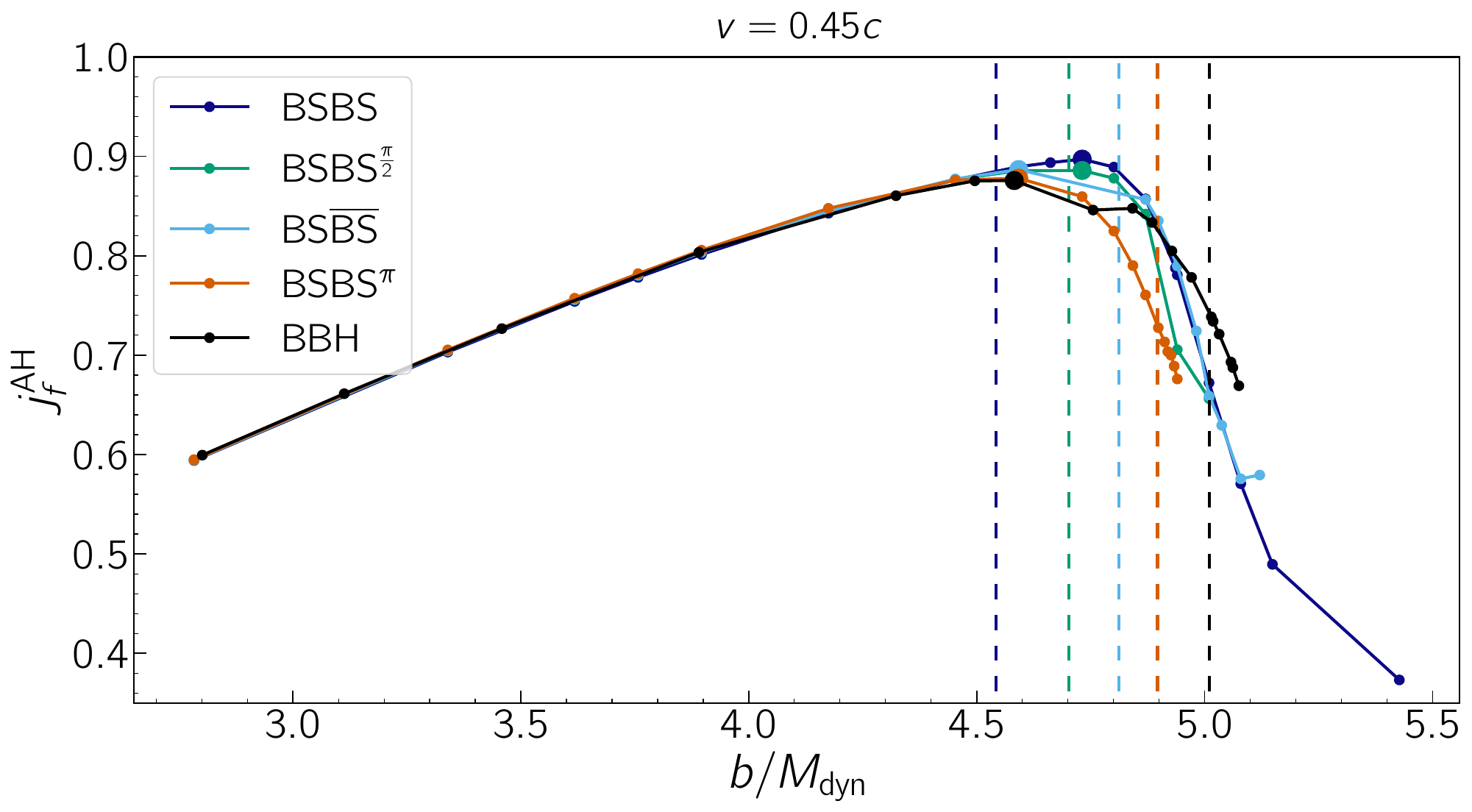}\\
  \includegraphics[width=0.49\textwidth]{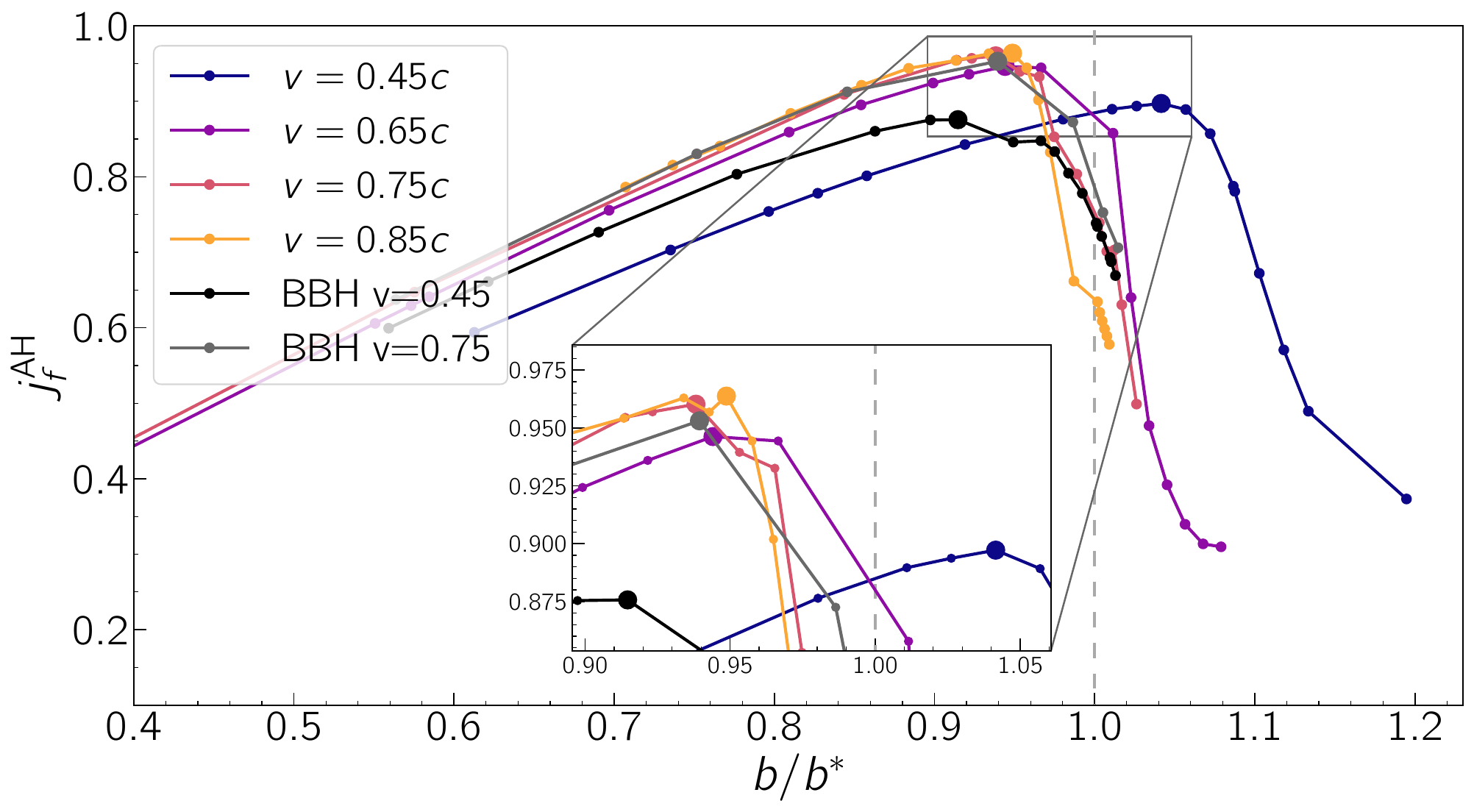}\hfill
 \includegraphics[width=0.49\textwidth]{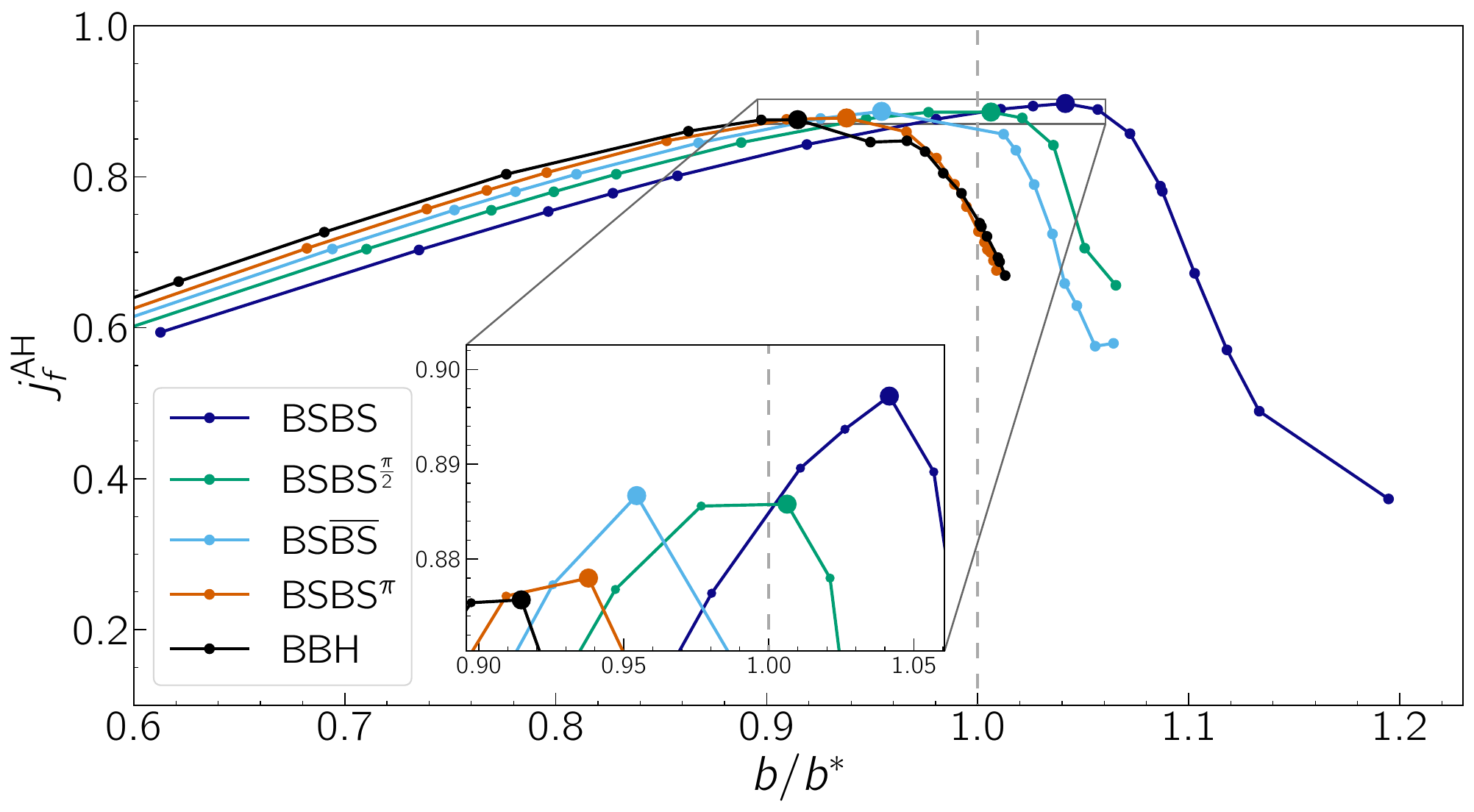}
  \caption{Dimensionless spin $j_f^{\rm AH}$ of the remnant BH as a
           function of $b/M_{\rm dyn}$ (top) and of the rescaled
           impact parameter $b/b^\ast$ (bottom) . Left: in-phase
           BSBS binaries at $v=0.45c$, $0.65c$, $0.75c$ and $0.85c$,
           and BBH binaries at $v=0.45c$ and $v\simeq0.75c$. Right:
           BSBS, BSBS$^{\frac{\pi}{2}}$, BS$\overline{\rm BS}$ and
           BSBS$^{\pi}$ binaries and the BBH binary at $v=0.45c$.
           Vertical dashed lines in the top panels mark the threshold
           $b^\ast$ of each sequence, the dashed line in the bottom
           panels marks $b=b^\ast$, and large circles mark the
           respective maxima. Insets show a zoom of the region
           around the maxima.}
  \label{fig:spin_vall}
\end{figure*}
We next compute the dimensionless spin of the final remnant according
to Eq.~\eqref{eq:jfin}. In the left panel of Fig.~\ref{fig:spin_vall},
we display the remnant spin as a function of $b/M_{\rm dyn}$ (top)
and as a function of the rescaled impact parameter $b/b^\ast$
(bottom) for different collision velocities of BSBS and BBH binaries.

In all cases, the remnant's spin
grows with the impact parameter until it reaches a maximum and then
drops sharply. This overall behaviour has also been observed for
BH binaries; see for instance Fig.~3 in Ref.~\cite{Sperhake:2009jz}.
The maximal spin obtained for a whole scan of $b$ values increases
with velocity. For the BSBS $v=0.75c$ sequence, it at $j_f^{\rm
AH}\simeq 0.96$, i.e.~a bit above the BBH maximum $0.953$ for
the same velocity.  We attribute this increase to the
fact that the BSBS binaries lose less angular momentum through GW
emission because (i) they generally radiate less due to their lower
compactness, and (ii) the attractive scalar interaction of the
in-phase BS binaries accelerates the merger, leaving less time to
radiate angular momentum away than in the BBH case~{(see Fig.~\ref{fig:Jrad_allv} and the discussion in Sec.~\ref{sec:res_erad})}.  Nevertheless, none of our remnants
approaches extremality for any initial boost velocity.

Besides the maximum value, the remnant spin also exhibits interesting
behaviour in the form of its location in the $b$ parameter space.
For BBH sequences, the spin peaks visibly below $b^\ast$, and well
before the radiated fraction of angular momentum and energy reach
their maxima. The BS binaries behave in the same way for $v\geq
0.65c$. For $v=0.45c$, however, they result in a remnant spin that
keeps growing past $b^{\ast}$ and peaks at larger impact parameter,
albeit well below the $b$ value of maximal radiated angular momentum;
cf.~Fig.~\ref{fig:Jrad_allv} in Sec.~\ref{sec:res_erad}.~{That the maximal remnant spins peaks away from the maxima of angular momentum radiation and energy ejecta (see Fig.~\ref{fig:Mej} and discussion in Sec.~\ref{sec:ejecta}) is consistent with angular-momentum balance arguments. Moreover, the presence of a plateau in $J_{\rm rad}$ for BSBS simulations around $b^{\ast}$(see Fig.~\ref{fig:Jrad_allv}) illustrates why these binaries can increase their remnant's spin past $b^{\ast}$.}

We display the final spin $j_f^{\rm AH}$ for the $v=0.45c$ BS and
BH sequences in more detail in the right panel of Fig.~\ref{fig:spin_vall}.
For small impact parameters $b/M_{\rm dyn}$, all binaries produce
remnants with the same spin, irrespective of the nature of the
colliding objects. This common feature eventually breaks down,
however, once $b$ reaches the realm of the BSBS sequence's
$b^{\ast}$ values~{($b/M_{\rm dym}\geq 4.5$)}. This occurs at $b^{\ast}$ for the in-phase BSBS sequence,
but that is simply because that sequence has the smallest $b^{\ast}$;
from that point on, the remnant spins of \textit{all} BS sequences
start deviating significantly from each other, i.e.~carry significant
imprint of the scalar interaction.~{A detailed understanding of this matter effect requires a finer exploration of the region $b^\ast<b<b_{\rm scat}$, which we leave for
future work.}

Among the $v=0.45c$ sequences, the in-phase BSBS binaries
produce the most rapidly spinning remnant, the BSBS$^{\frac{\pi}{2}}$
and BS$\overline{\text{BS}}$ binaries intermediate ones, while the
repulsive BSBS$^\pi$ binary yields a maximal spin that is essentially
identical to that of the BBH sequence. We interpret this behaviour
in terms of angular-momentum balance arguments. An attractive
interaction drives the stars to merge quickly, so that less angular
momentum is radiated away and more of it is retained by the remnant,
whereas the repulsive interaction keeps the binary apart for longer
and sheds, therefore, a larger fraction of its angular momentum in
GWs, much like a pair of BHs. Nevertheless, the
differences between the maximal spins remain small, and in no case
do we find remnants approaching extremality.

After reaching the maximum, the spins decrease rapidly with increasing
$b$ for all binary sequences. Upon closer inspection, however, we
observe mild variations in the degree of this drop: a more gradual
decrease for BBH binaries, and a slightly sharper fall-off for the
in-phase BSBS binary.~{This sharper fall-off cannot be attributed to $J_{\rm rad}$, which increases only midly with $b$ in this range. Instead, this} coincides, on the supercritical side, with the formation
of hyperdense BSs (Sec.~\ref{sec:res_hyperdense}), and with the peak in the ejected energy (Sec.~\ref{sec:ejecta}).} We~{therefore} interpret this
behaviour as a further signature of the scalar~{{matter:} effects}: scalar matter that remains outside the horizon may carry away angular momentum that is neither radiated in GWs nor accreted by the
final BH.

\subsection{Radiated energy and angular momentum}
\label{sec:res_erad}
\begin{figure*}[t]
  \centering
    \includegraphics[width=0.49\textwidth]{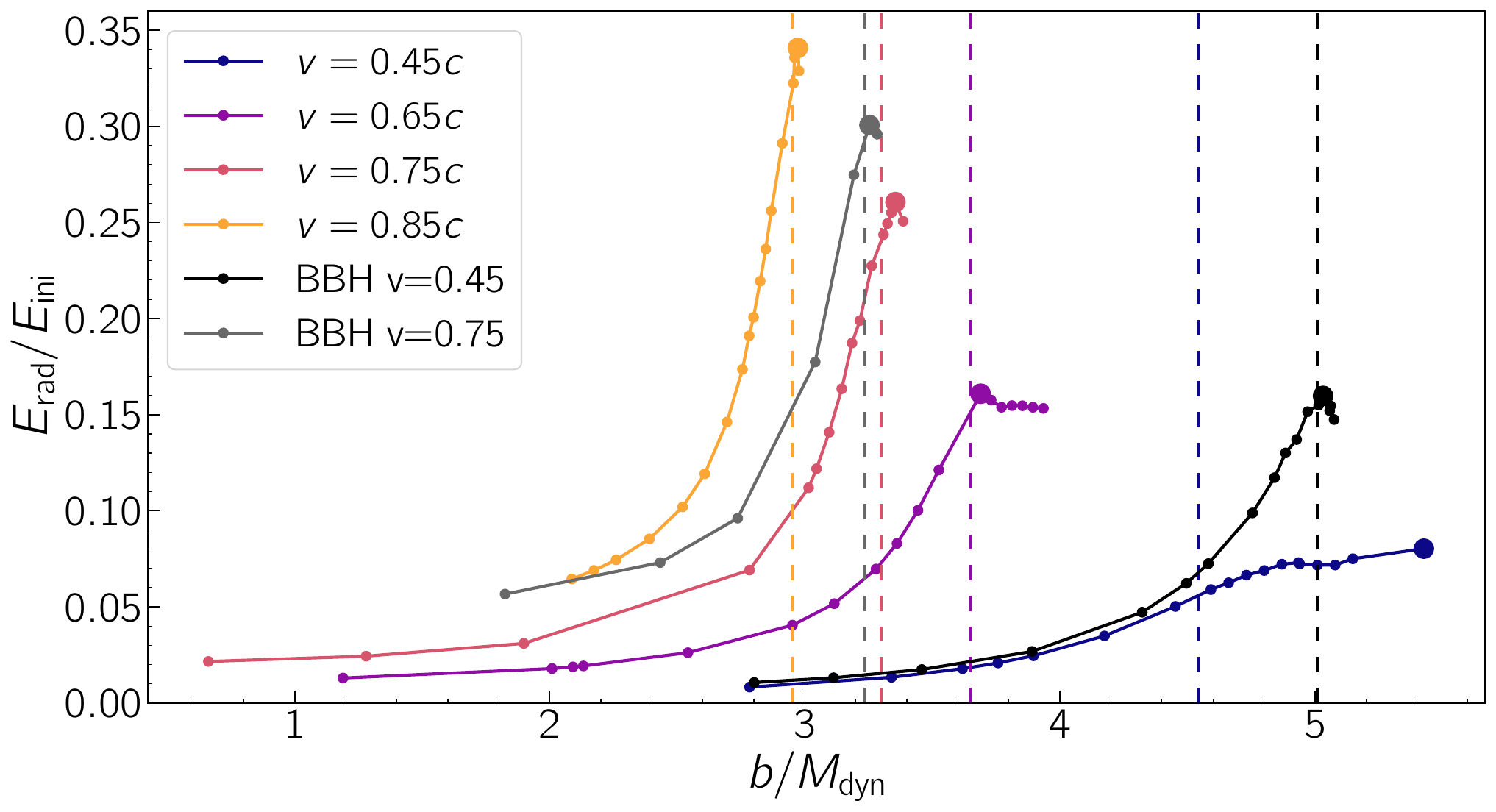}\hfill
    \includegraphics[width=0.49\textwidth]{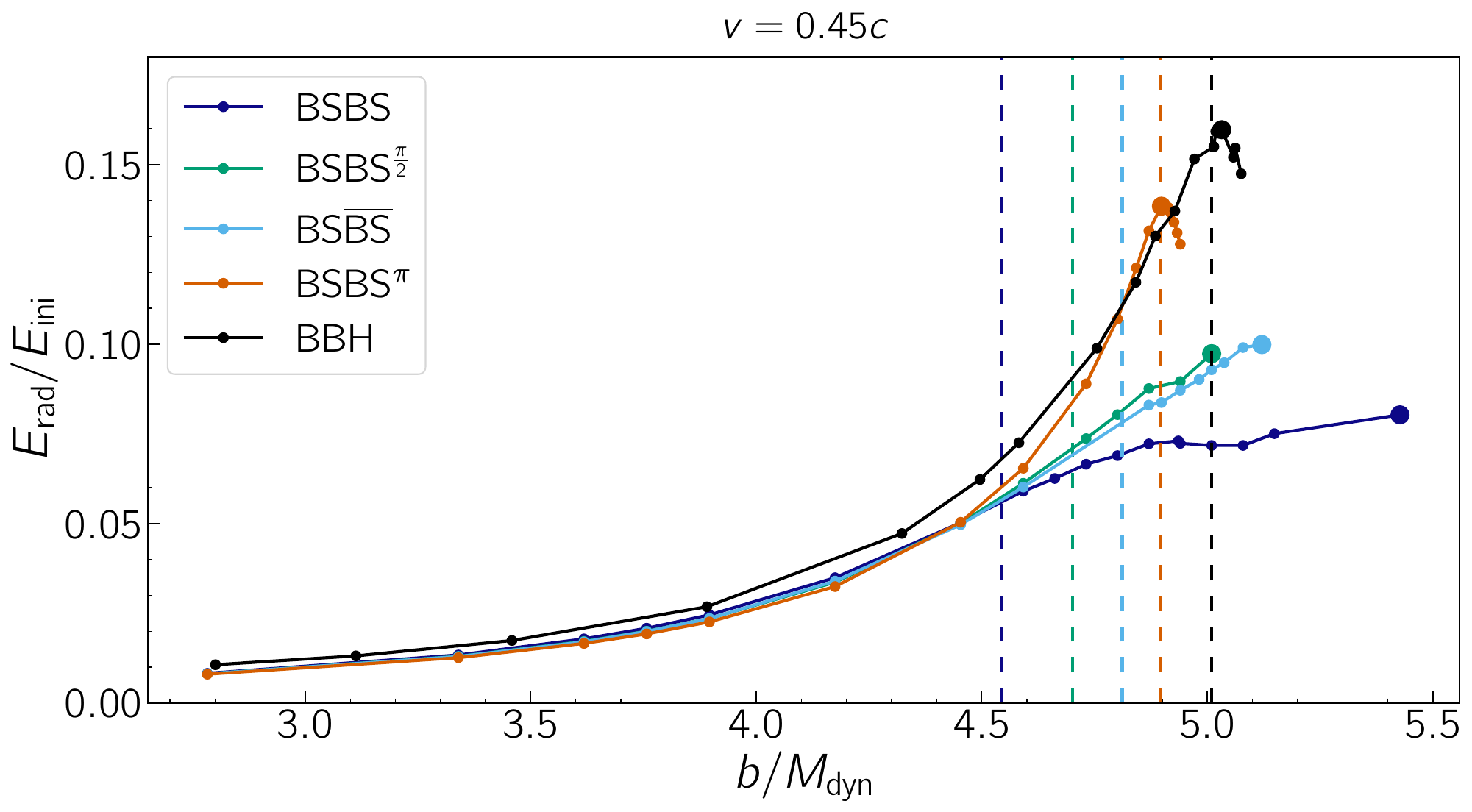}\\
    \includegraphics[width=0.49\textwidth]{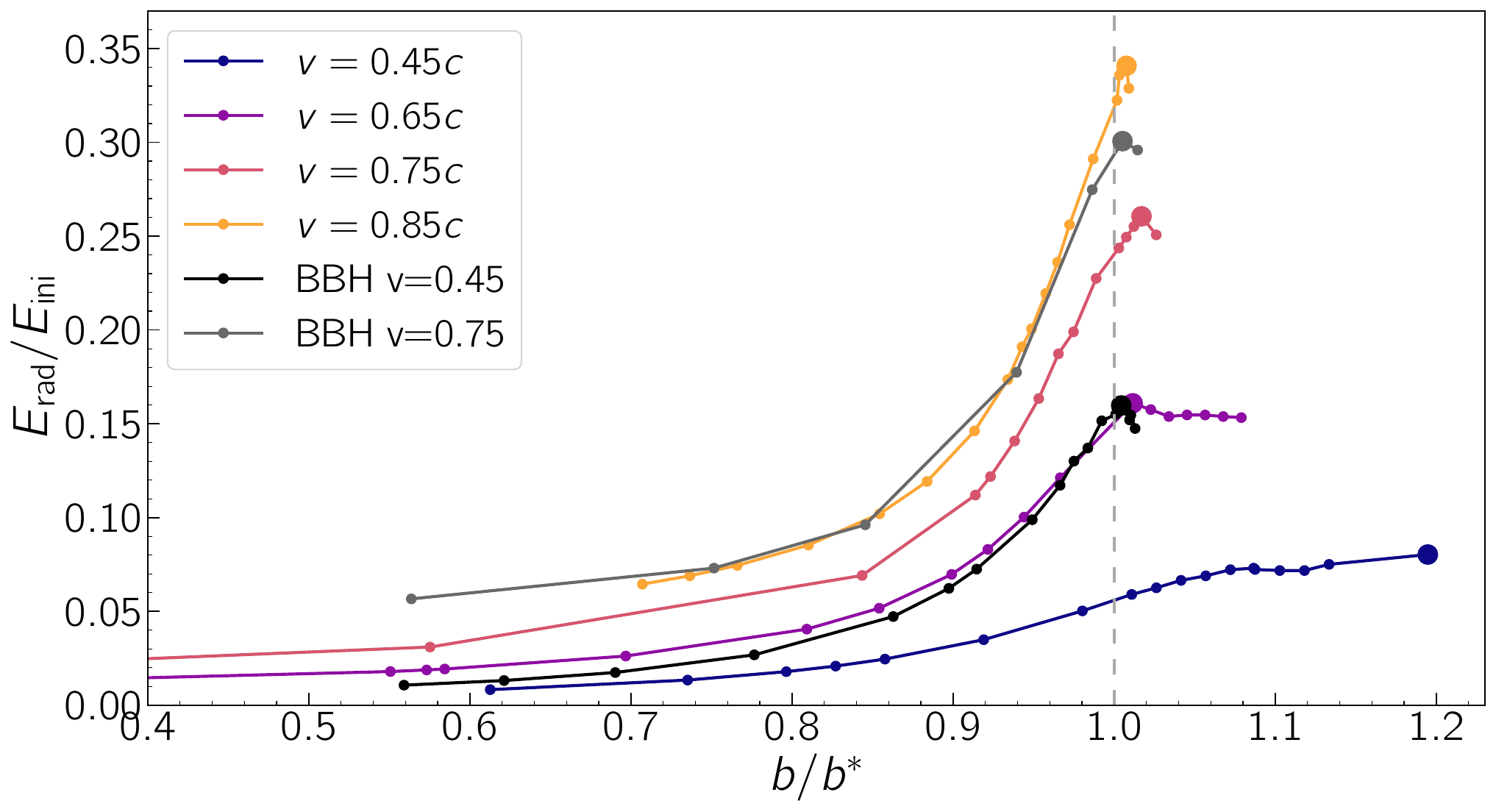}\hfill
    \includegraphics[width=0.49\textwidth]{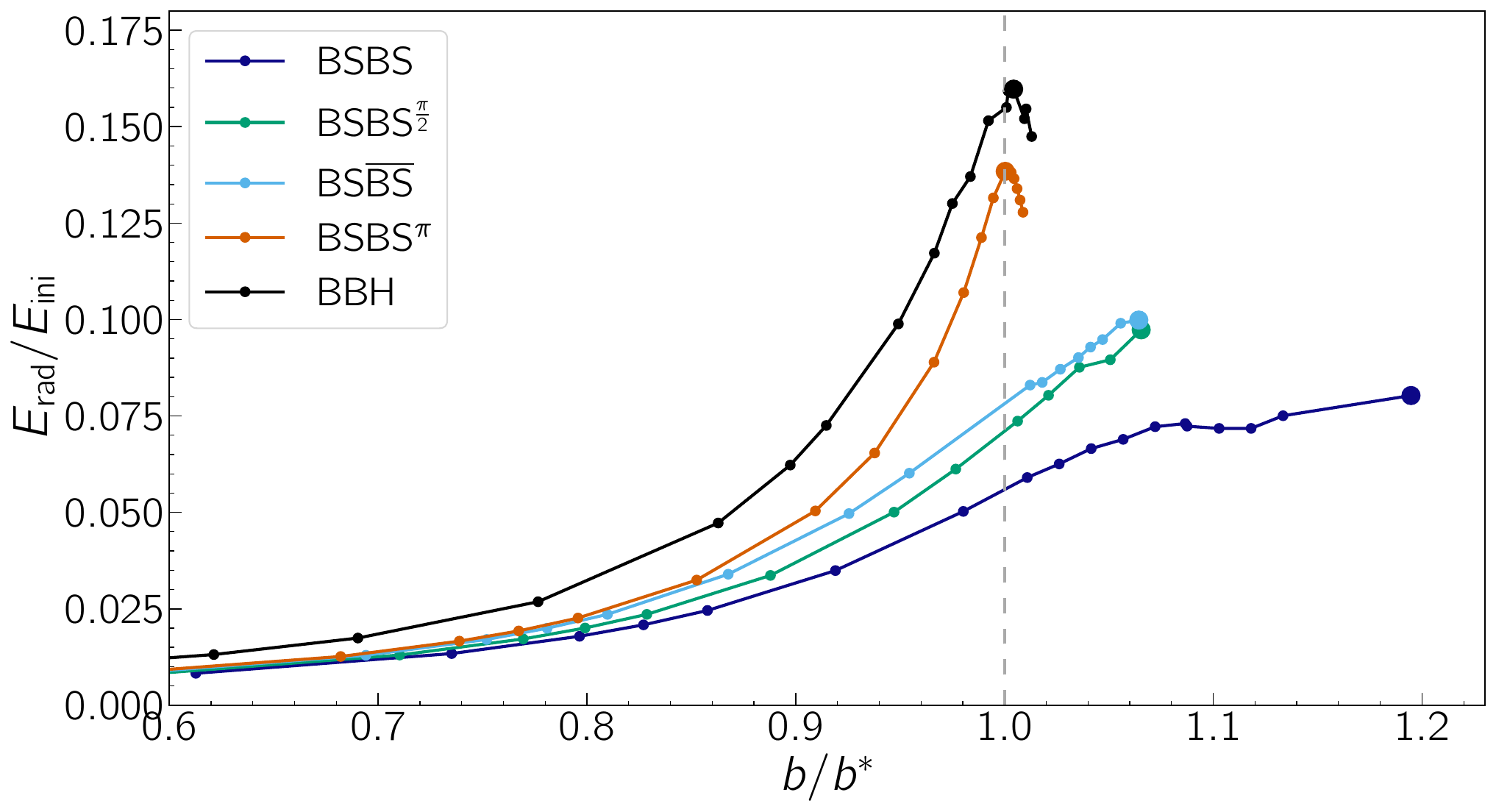}
  \caption{Fraction of the initial energy as a function of
           $b/M_{\rm dyn}$ (top) and of the rescaled impact parameter
           $b/b^\ast$ (bottom) . Left: in-phase BSBS binaries at
           $v=0.45c$, $0.65c$, $0.75c$ and $0.85c$, and BBH binaries
           at $v=0.45c$ and $v\simeq0.75c$. Right: BSBS,
           BSBS$^{\frac{\pi}{2}}$, BS$\overline{\rm BS}$ and
           BSBS$^{\pi}$ binaries and the BBH binary at $v=0.45c$.
           Vertical dashed lines in the top panels mark the threshold
           $b^\ast$ of each sequence, the dashed line in the bottom
           panels marks $b=b^\ast$, and large circles mark the
           respective maxima.
          }
  \label{fig:Erad_allv}
\end{figure*}
\begin{figure*}[t]
  \centering
    \includegraphics[width=0.49\textwidth]{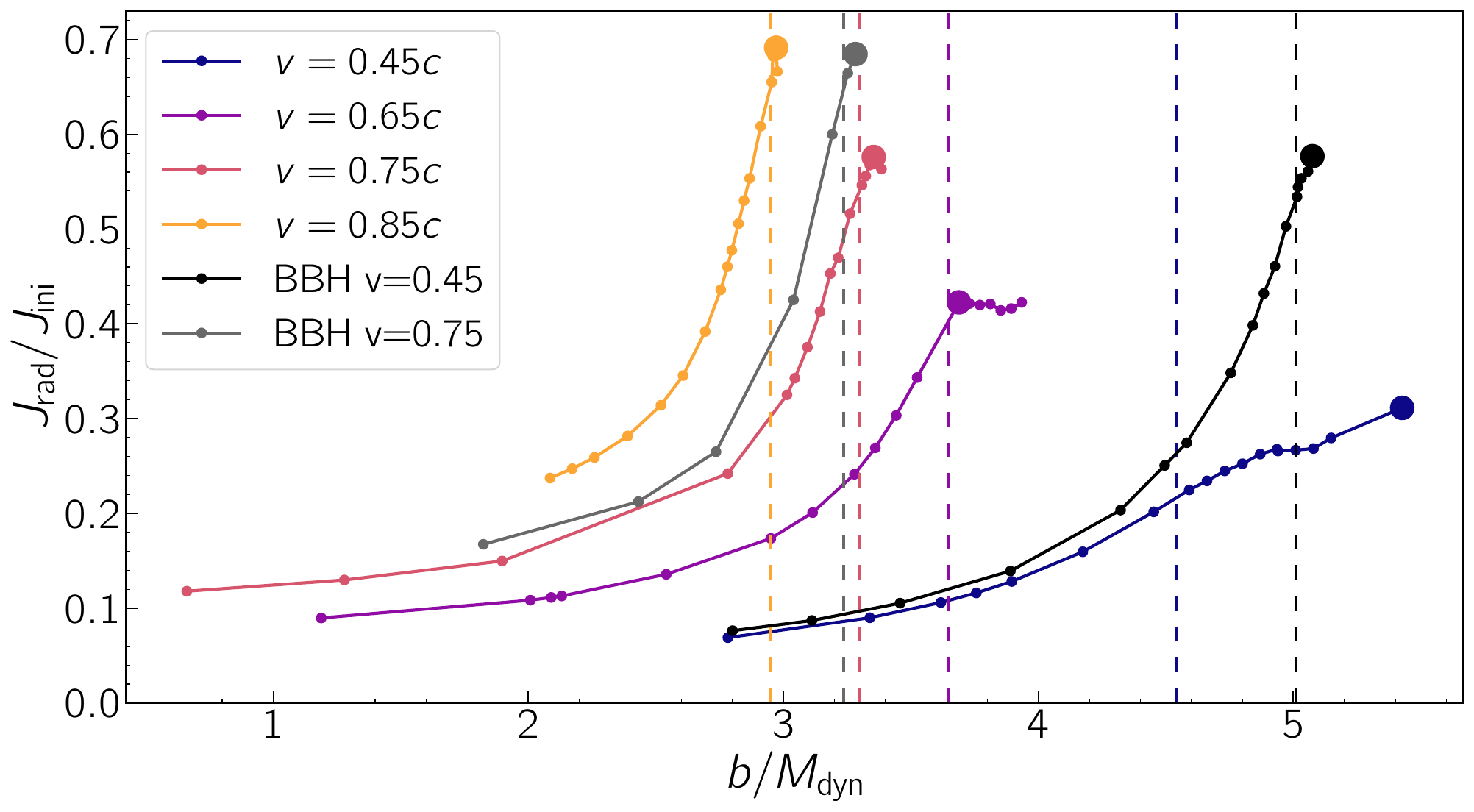}\hfill
    \includegraphics[width=0.49\textwidth]{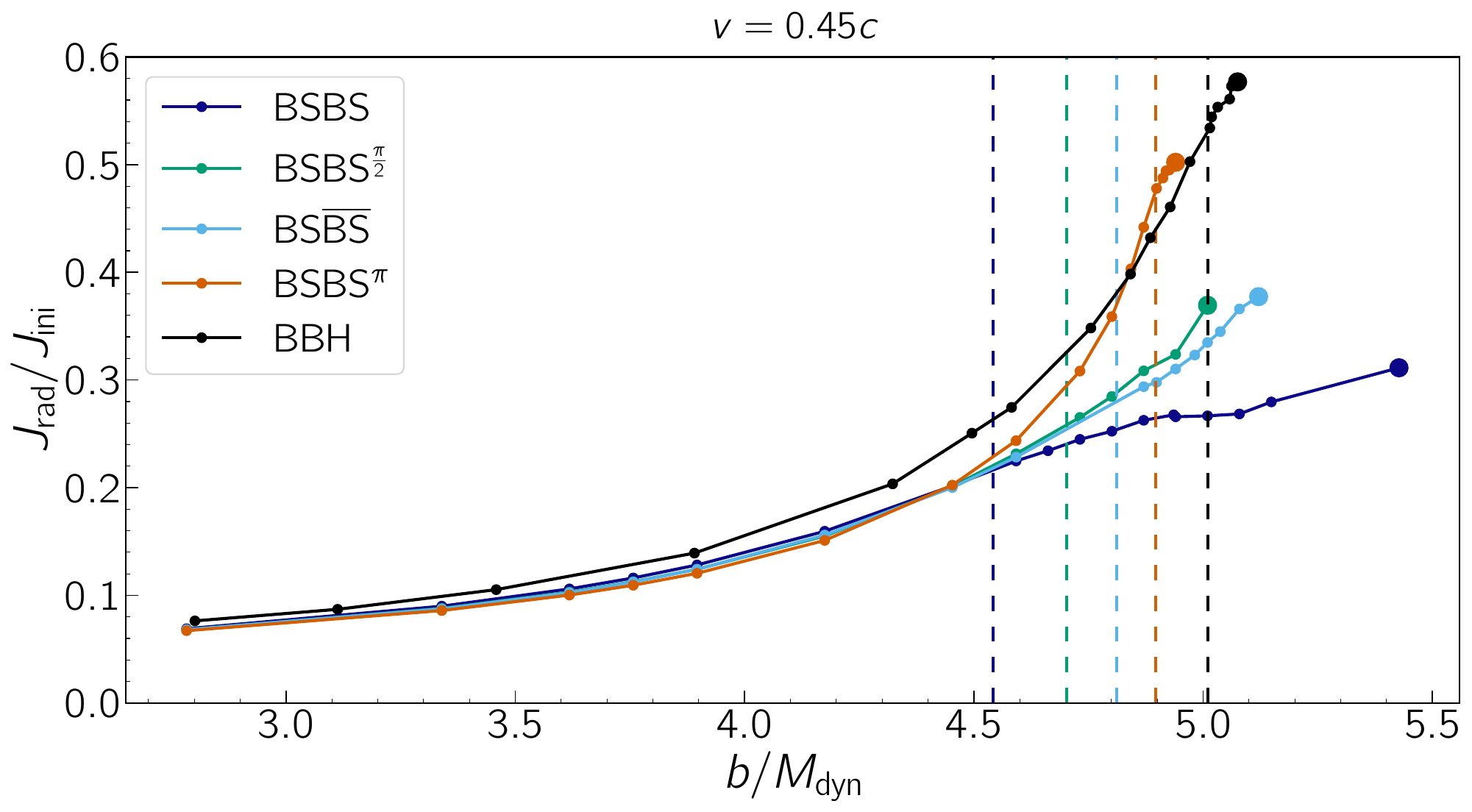}\\
    \includegraphics[width=0.49\textwidth]{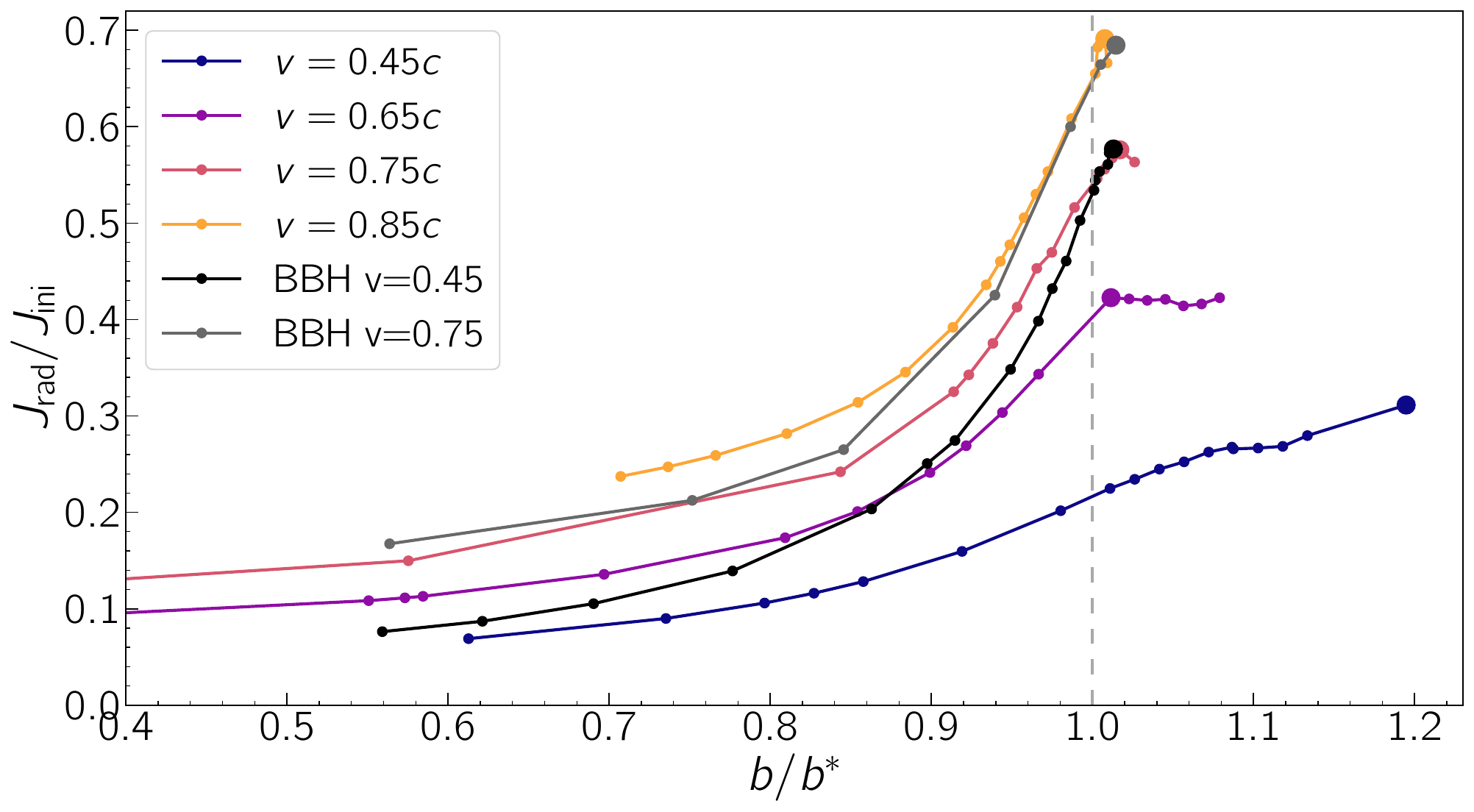}\hfill
    \includegraphics[width=0.49\textwidth]{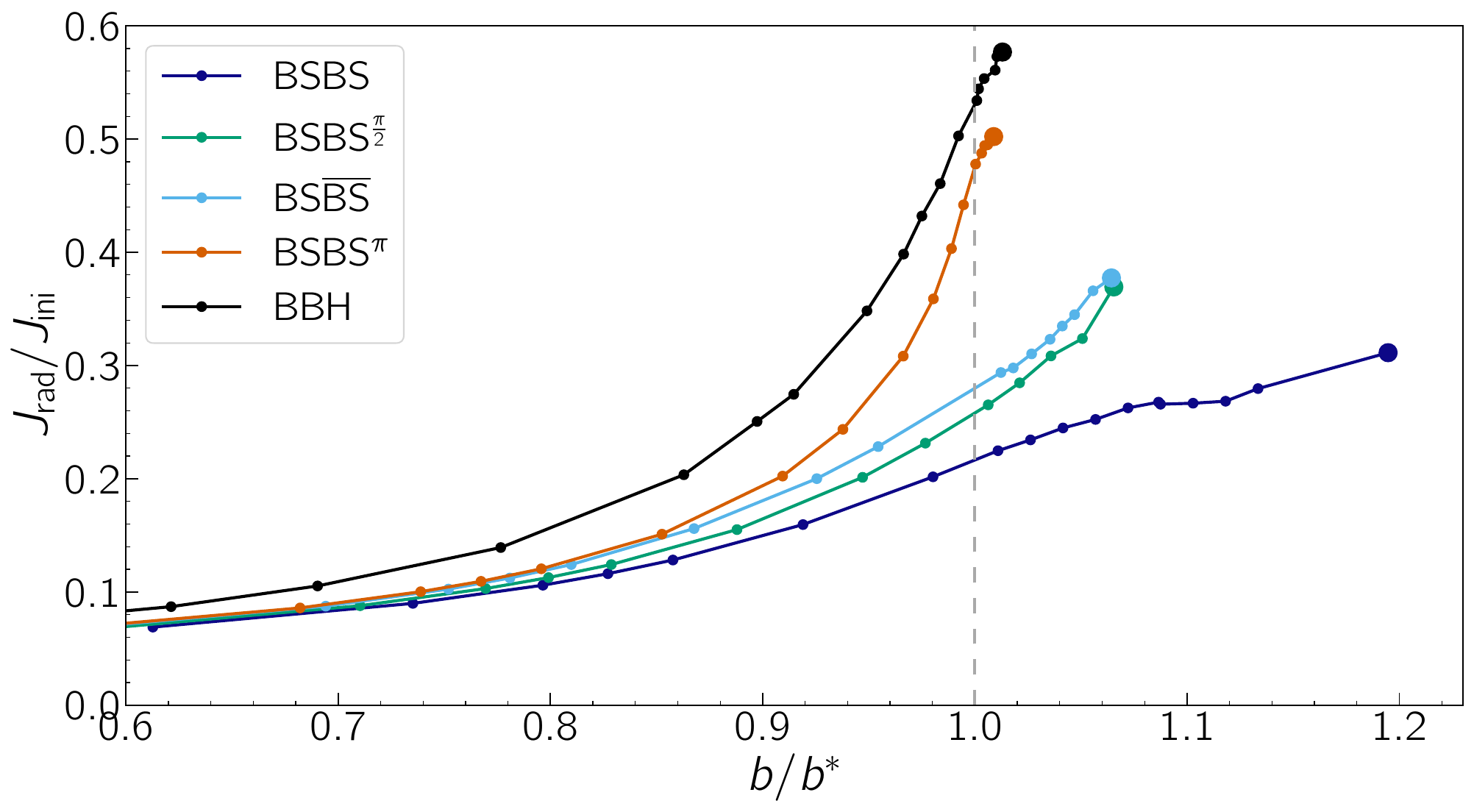}
  \caption{Fraction of the initial angular momentum as a
           function of $b/M_{\rm dyn}$ (top) and of the rescaled
           impact parameter $b/b^\ast$ (bottom) . Left: in-phase
           BSBS binaries at $v=0.45c$, $0.65c$, $0.75c$ and $0.85c$,
           and BBH binaries at $v=0.45c$ and $v\simeq0.75c$. Right:
           BSBS, BSBS$^{\frac{\pi}{2}}$, BS$\overline{\rm BS}$ and
           BSBS$^{\pi}$ binaries and the BBH binary at $v=0.45c$.
           Vertical dashed lines in the top panels mark the threshold
           $b^\ast$ of each sequence, the dashed line in the bottom
           panels marks $b=b^\ast$, and large circles mark the
           respective maxima.
          }
  \label{fig:Jrad_allv}
\end{figure*}
We now use the radiated energy and angular momentum, introduced in
Sec.~\ref{sec:diagnostics}, as a diagnostic of matter effects in
our collisions. In the left panels of Fig.~\ref{fig:Erad_allv}, we
display the fraction of the initial energy radiated through GW
emission as a function of $b/M_{\rm dyn}$ and of $b/b^\ast$ for
in-phase BSBS binaries at different velocities, together with the
BBH sequences at $v=0.45c$ and $v=0.75c$.  As expected, the GW
emission grows rapidly with the boost velocity, since a larger
fraction of the {binary's} energy is stored in kinetic {form} and
can be converted into radiation.
{Although $E_{\rm rad}$ is known to reach a global maximum at $b_{\rm scat}$ for $\gamma_{\rm L} \leq 3.25 (v\simeq 0.951)$~\cite{Zhu:2026mhn}, it is expected to also display a local maximum near $b^{\ast}$. The former is attributed to zoom-whirl behaviour, whereas the latter can be understood as a consequence of the critical scaling~\eqref{eq:n_scaling}, since a fraction of the initial energy is radiated per orbit~\cite{Gundlach:2012aj}.}

In addition to the overall increase of $E_{\rm rad}$ with boost
velocity, we also observe significant changes in the functional
relation $E_{\rm rad}(b)$.  At high velocities, $v\geq0.65c$, the
radiated GW energy rises steeply towards the threshold and peaks
just above it, in close analogy with grazing BH
collisions~\cite{Sperhake:2009jz}. At $v=0.45c$, in contrast, the
BS binary displays no such sharp maximum: the radiated fraction
saturates above the threshold and remains well below that of the
corresponding BBH, which peaks sharply at its threshold. A milder
version of this plateau beyond the maximum is still visible {for
the} $v=0.65c$ {BSBS} sequence. We can interpret this saturation
in terms of matter effects as follows. At low velocities, the stars
spend a longer time close to each other, so that part of the energy
can be transferred to the scalar matter either in the form of a
metastable transient or of debris, rather than being radiated in
GWs. As the velocity increases, the encounter becomes increasingly
short{er} and {more} impulsive, leaving little time for such
matter-mediated processes.  As expected by the matter-does-not-matter
conjecture, at higher velocities the kinetic energy dominates over
the internal structure of the stars. Accordingly, at $v=0.75c$, the
BSBS and BBH sequences display a very similar behaviour, both peaking
just above their respective thresholds, although the BS binary still
radiates a somewhat smaller fraction of its energy.

We next display the fraction of the initial angular momentum
radiated~{through} GW {emission} in the left panel of
Fig.~\ref{fig:Jrad_allv}.  For the BSBS sequences with $v\geq0.65c$
{ and} for both BBH sequences, the radiated fraction rises steeply
towards the threshold and peaks just above it.  {For our BS{BS} sequence at $v=0.45c$, in contrast, the radiated angular momentum}
displays no sharp maximum {in $b$.} Instead, the radiated fraction
grows more slowly with a gradual flattening beyond the threshold
and remains far below the peak value of the BBH sequence with the
same velocity. A similar flattening above $b^{\ast}$ is also visible for
the $v=0.65c$ BSBS sequence. As for the energy, we interpret this
saturation as a signature of the scalar matter, which retains part
of the angular momentum of the binary, in the form of a metastable
transient or of debris, instead of radiating it away.

The results for the angular momentum reveal another subtle result.
Consider, for this purpose, the bottom left panels of
Figs.~\ref{fig:Erad_allv} and \ref{fig:Jrad_allv}, where $E_{\rm
rad}$ and $J_{\rm rad}$ are plotted as a function of the rescaled
$b/b^{\ast}$ for different velocities. In both panels, the BS curves in
the region around $b^{\ast}$ appear vertically shifted relative to their
BH counter parts; {cf.~for example the grey and red curves for
BSBS and BBH with $v=0.75c$, respectivey.} For $J_{\rm rad}$, the
BSBS $v=0.85c$ ($v=0.75c$) results closely agree with those for the
BBH $v=0.75c$ ($v=0.45c$) sequence. For $E_{\rm rad}$, the situation
is less clear, but still indicates that a given BS sequence radiates
comparably to a BH one with lower velocity.  In other words, a BS
binary requires a larger boost to radiate the same fraction of its
angular momentum (and possible energy) as a BH binary, but the
difference shrinks as the velocity increases.

Let us now consider the BS sequences along with the BBH one for
$v=0.45c$.  The fraction of the initial energy radiated in the form
of GWs is shown in the right panel of Fig.~\ref{fig:Erad_allv}. As
for the remnant spin, the relative phase of the star leaves no
imprint on the emitted radiation for small impact parameters,
$b/M_{\rm dyn}\lesssim 4.5$. Once again, this commonality breaks
down once $b$ approaches the first $b^{\ast}$ which, for $v=0.45c$, is
$b^{\ast}\approx 4.55$ for the attractive BSBS binaries.  From thereon,
radiation becomes a direct probe of the scalar interactions, just
as we have already seen for the remnant spin.  The radiated fractional
energy is smallest for BSBS attractive case, intermediate for
BSBS$^{\frac{\pi}{2}}$ and BS$\overline{\text{BS}}$ cases, and
largest for the repulsive BSBS$^\pi$ family.

Nevertheless, none of the BS binaries reaches the maximal fraction
radiated by the BBH family, which remains the most efficient emitter
of GWs. This is naturally explained by the extended nature of BSs:
being less compact than BHs, they produce a weaker quadrupole source
and radiate less efficiently whether or not some energy is deposited
into scalar debris surrounding the merger remnant.  For larger
impact parameters beyond $b^{\ast}$, parts of the energy can furthermore
be tied up in in scalar matter outside the horizon instead of being
radiated away in GWs; cf.~Sec.~\ref{subsec:Mej}. Surprisingly, the
BSBS$^{\pi}$ stands out among our BSBS binaries: it is the only
$v=0.45c$ sequence whose emission displays a sharp maximum near the
$b^\ast$ threshold much like the
BBH collisions.~{Recalling that BSs do not have a clear-cut outer bounday, we speculate that the repulsive interaction in the BSBS$^{\pi}$ configuration reduces the overlap of scalar fields of the two progenitors, resulting in a more ``BH-like" evolution than for the in-phase BSBS binary.}

The fraction of the initial angular momentum radiated in GWs for
$v=0.45c$ is shown in the right panels of Fig.~\ref{fig:Jrad_allv}.
As for the radiated energy, the BS sequences coincide for small
impact parameters, separate at the threshold of the attractive BSBS
binary, and follow the same ordering, with the repulsive BSBS$^\pi$
binary again approaching the BBH curve. As expected from angular-momentum
balance, this ordering is the reverse of that found for the maximal
remnant spin in Sec.~\ref{sec:res_spin}, with the BSBS$^{\frac{\pi}{2}}$
and BS$\overline{\rm BS}$ binaries nearly indistinguishable.
We now use the radiated energy and angular momentum, introduced in
Sec.~\ref{sec:diagnostics}, as a diagnostic of matter effects in
our collisions. In the left panels of Fig.~\ref{fig:Erad_allv}, we
display the fraction of the initial energy radiated through GW
emission as a function of $b/M_{\rm dyn}$ and of $b/b^\ast$ for
in-phase BSBS binaries at different velocities, together with the
BBH sequences at $v=0.45c$ and $v=0.75c$.  As expected, the GW
emission grows rapidly with the boost velocity, since a larger
fraction of the {binary's} energy is stored in kinetic {form} and
can be converted into radiation.

In addition to the overall increase of $E_{\rm rad}$ with boost
velocity, we also observe significant changes in the functional
relation $E_{\rm rad}(b)$.  At high velocities, $v\geq0.65c$, the
radiated GW energy rises steeply towards the threshold and peaks
just above it, in close analogy with grazing BH
collisions~\cite{Sperhake:2009jz}. At $v=0.45c$, in contrast, the
BS binary displays no such sharp maximum: the radiated fraction
saturates above the threshold and remains well below that of the
corresponding BBH, which peaks sharply at its threshold. A milder
version of this plateau beyond the maximum is still visible {for
the} $v=0.65c$ {BSBS} sequence. We can interpret this saturation
in terms of matter effects as follows. At low velocities, the stars
spend a longer time close to each other, so that part of the energy
can be transferred to the scalar matter either in the form of a
metastable transient or of debris, rather than being radiated in
GWs. As the velocity increases, the encounter becomes increasingly
short{er} and {more} impulsive, leaving little time for such
matter-mediated processes.  As expected by the matter-does-not-matter
conjecture, at higher velocities the kinetic energy dominates over
the internal structure of the stars. Accordingly, at $v=0.75c$, the
BSBS and BBH sequences display a very similar behaviour, both peaking
just above their respective thresholds, although the BS binary still
radiates a somewhat smaller fraction of its energy.

\subsection{Prompt versus delayed collapse}
\label{sec:res_hyperdense}
\begin{figure*}[t]
  \centering
  \includegraphics[width=0.49\textwidth]{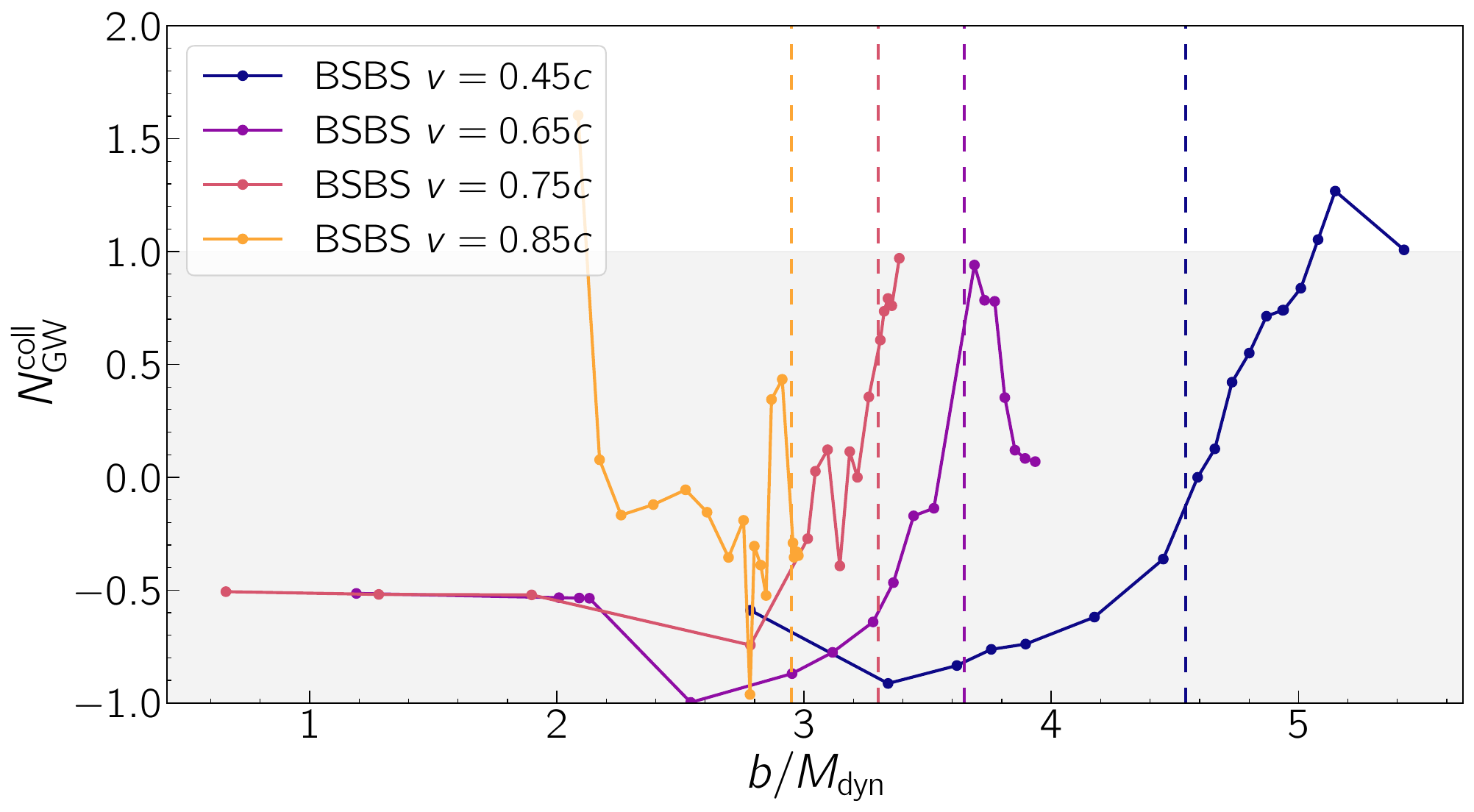}  \hfill
  \includegraphics[width=0.49\textwidth]{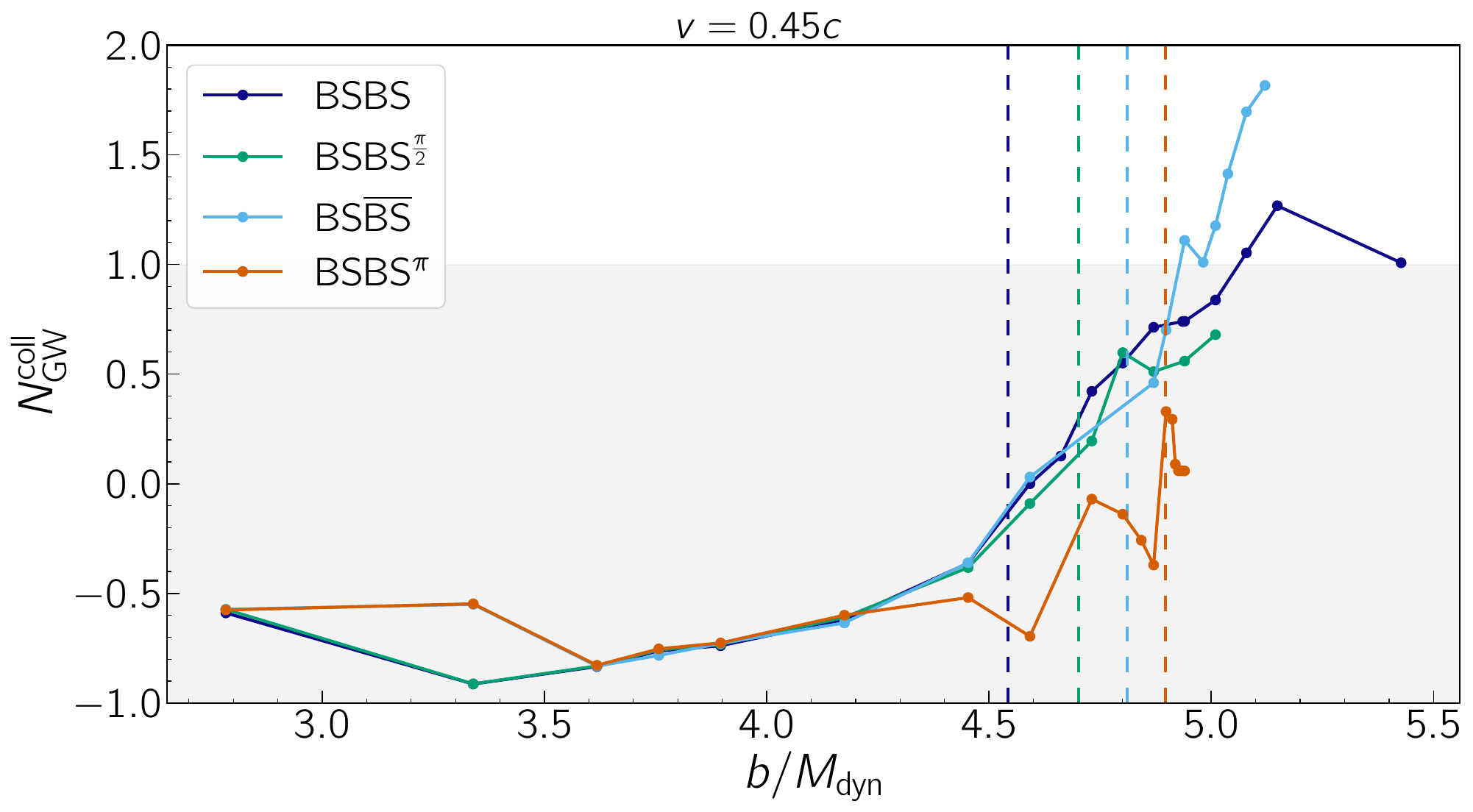}
  \caption{Number of GW cycles $N_{\rm GWmrg}$ between the peak of the
           GW signal and AH formation as a function of $b/M_{\rm
           dyn}$. Left: in-phase BSBS binaries at $v=0.45c$, $0.65c$,
           $0.75c$ and $0.85c$.  Right: BSBS, BSBS$^{\frac{\pi}{2}}$,
           BSBS$^{\pi}$ and BS$\overline{\text{BS}}$ binaries at
           $v=0.45c$. The vertical dashed lines mark the threshold
           $b^\ast$ of each configuration, and the shaded region,
           $N_{\rm GWmrg}\leq1$, indicates prompt collapse.
          }
  \label{fig:hdense}
\end{figure*}
\begin{figure*}[t]
  \centering
  \includegraphics[width=1.0\textwidth]{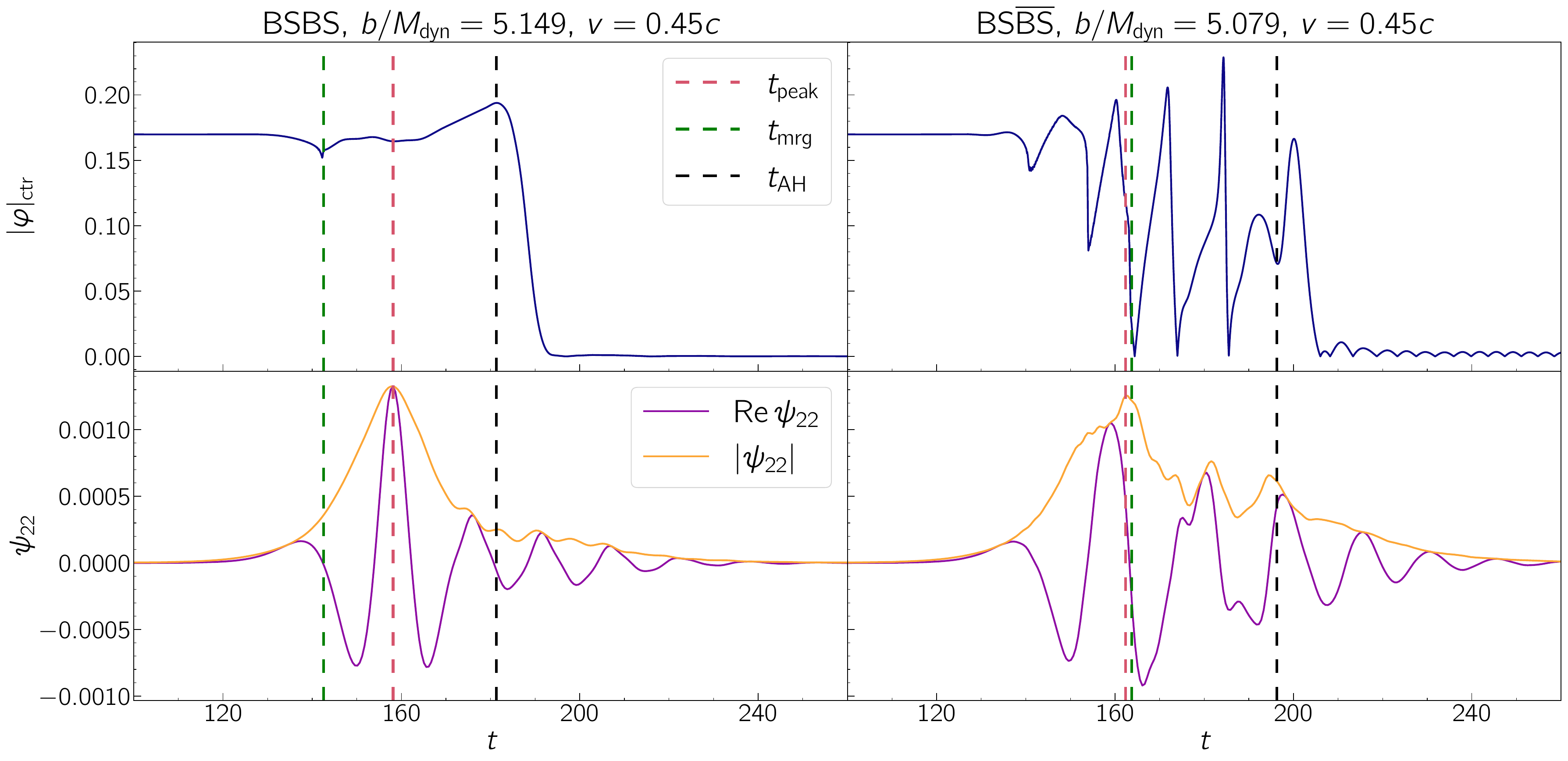}.
  \caption{Central scalar-field amplitude $|\varphi|_{\rm ctr}$ (top) and
           real part and amplitude of $\Psi_4^{(2,2)}$ (bottom) as a
           function of time for two hyperdense remnants at $v=0.45c$.
           Left: BSBS binary at $b/M_{\rm dyn}=5.149$, and Right:
           BS$\overline{\rm BS}$ at $b/M_{\rm dyn}=5.079$. Vertical
           lines mark $t_{\rm peak}$, $t_{\rm mrg}$ and $t_{\rm
           AH}$ in units of $\mu^{-1}$.
          }
  \label{fig:scalarAmp}
\end{figure*}
We now apply the criterion of Sec.~\ref{subsec:hypdstar} to check
our simulation for the formation of hypermassive BSs.  The results
for in-phase BSBS binaries at different velocities are summarized
in the left panel of Fig.~\ref{fig:hdense}. We find some evidence
for the formation of a transient hypermassive BS: for impact
parameters slightly above the threshold $b^\ast$, BSBS binaries
with $v=0.45c$ first merge into a single, hyperdense star, which
survives for more than one GW cycle (unshaded region) after the
peak of the GW signal before collapsing to a BH. This metastable
transient can be interpreted as the BS analogue of the hypermassive
NS formed in binary NS mergers \cite{Bauswein:2013jpa}.  The situation
is less clear-cut for $v=0.65$ and $v=0.75$. Indeed, the common AH
still forms long after the merger of the two stars, but for any
$b$, the number of GW cycles accumulated in the meantime remains
below our criterion $N_{\rm cycle}\lesssim1$, even though it gets
close near $b=b^{\ast}$.  For $v=0.85c$, we find no metastable BS at
all.  This diagnostic indicates that for velocities above $v\simeq0.65$
the kinetic energy of the collision dominates over the matter content
of the stars, so that the latter no longer {significantly} affects
the outcome of the merger and the dynamics approach the BH limit.

In the right panel of Fig.~\ref{fig:hdense}{, we show how the
specifics of the scalar matter affect the formation of hypermassive
BSs for fixed} $v=0.45c$. Quite remarkably, only the BSBS and
BS$\overline{\text{BS}}$ binaries are capable of forming a metastable
BS, whereas none is found for the BSBS$^{\frac{\pi}{2}}$ and BSBS$^\pi$
sequences. 
Our expectation has always been that the matter effects present in both BSBS$^{\pi/2}$ and BS$\overline{\text{BS}}$ should be bracketed by those of BSBS$^{\pi}$ (repulsive interaction) and in-phase BSBS (attractive interaction). The presence of a hyperdense BS for BS$\overline{\text{BS}}$ but not for BSBS$^{\pi/2}$ could indicate a more attractive interaction in a BS$\overline{\text{BS}}$ binary than in  a BSBS$^{\frac{\pi}{2}}$ one. The lack of hyperdense BS in the BSBS$^{\pi}$ reflects the fact that, as mentioned above, this sequence resembles most closely the behaviour of BHs. 

In Fig.~\ref{fig:scalarAmp} we illustrate the time evolution of the
central scalar-field amplitude $|\phi_{\rm ctr}|$ as a function of
time for two representative binaries, one BSBS and one BS$\overline{\rm
BS}$ configuration, that form a hypermassive BS at merger.  We see
that the scalar-field amplitude does not vanish at the {time} $t_{\rm
peak}$ of peak GW amplitude, nor at the time of merger $t_{\rm mrg}$
when the two objects merge into a single star. Rather $|\phi_{\rm
ctr}(t)|$ exhibits some oscillations or a gradual increase until
the common AH forms at $t_{\rm AH}$.  The absence of a metastable
transient in the {BSBS$^\pi$ sequence} is naturally explained by
the repulsive nature of the scalar interaction which keeps the two
stars apart for longer time before the encounter, during which the
binary sheds a large fraction of its angular momentum in GWs (see
Fig.~\ref{fig:Jrad_allv}), so that the merging objects no longer
carry enough angular momentum to settle into a metastable transient.
This picture is supported by several other features: (i) for
BSBS$^\pi$, the common (peanut-shaped) AH always forms before the
two cores have merged; (ii) these binaries radiate the largest
amounts of energy; (iii) compared to the other sequences, BSBS$^\pi$
binaries leave the smallest amount of debris which, we regard as
the main reason they behave most ``BH-like''.

{We finally note that some} BBH configurations close to $b^\ast$ exceed {our} threshold for
{hypermassive criterion}, $N_{\rm GWmrg}\ge 1$. Nevertheless, we do not include them
in Fig.~\ref{fig:hdense}, as these binaries evidently
cannot form hypermassive stars. 
This is formally
corroborated by the fact that they do not meet our~{first} hyperdense remnant criterion: their trajectories always merge \textit{after} the common AH has formed, so that $t_{\rm AH}<t_{\rm
mrg}$.~{More specifically, for $b<b^\ast$ the common AH forms before the GW peak, so that $N_{\rm GW}^{\rm coll}$ only describes the dynamics inside a horizon. For $b<b^\ast$, in contrast, the GW peak occurs before AH formation and merger, $t_{\rm peak}<t_{\rm AH}<t_{\rm mrg}$, so that $N_{\rm GW}^{\rm coll}>1$ reflects zoom-whirl dynamics of the two BHs.}
{One might be tempted to regard the formation of a hyper massive
star as the BS's ``low brow'' analog of performing zoom-whirl orbits;
certainly both, zoom-whirl orbits and a stage as hypermassive star
serve the purpose of shedding excess angular momentum.} 

\subsection{Scalar matter outside the remnant}
\label{sec:ejecta}
\begin{figure*}[t]
  \centering
  \includegraphics[width=0.49\textwidth]{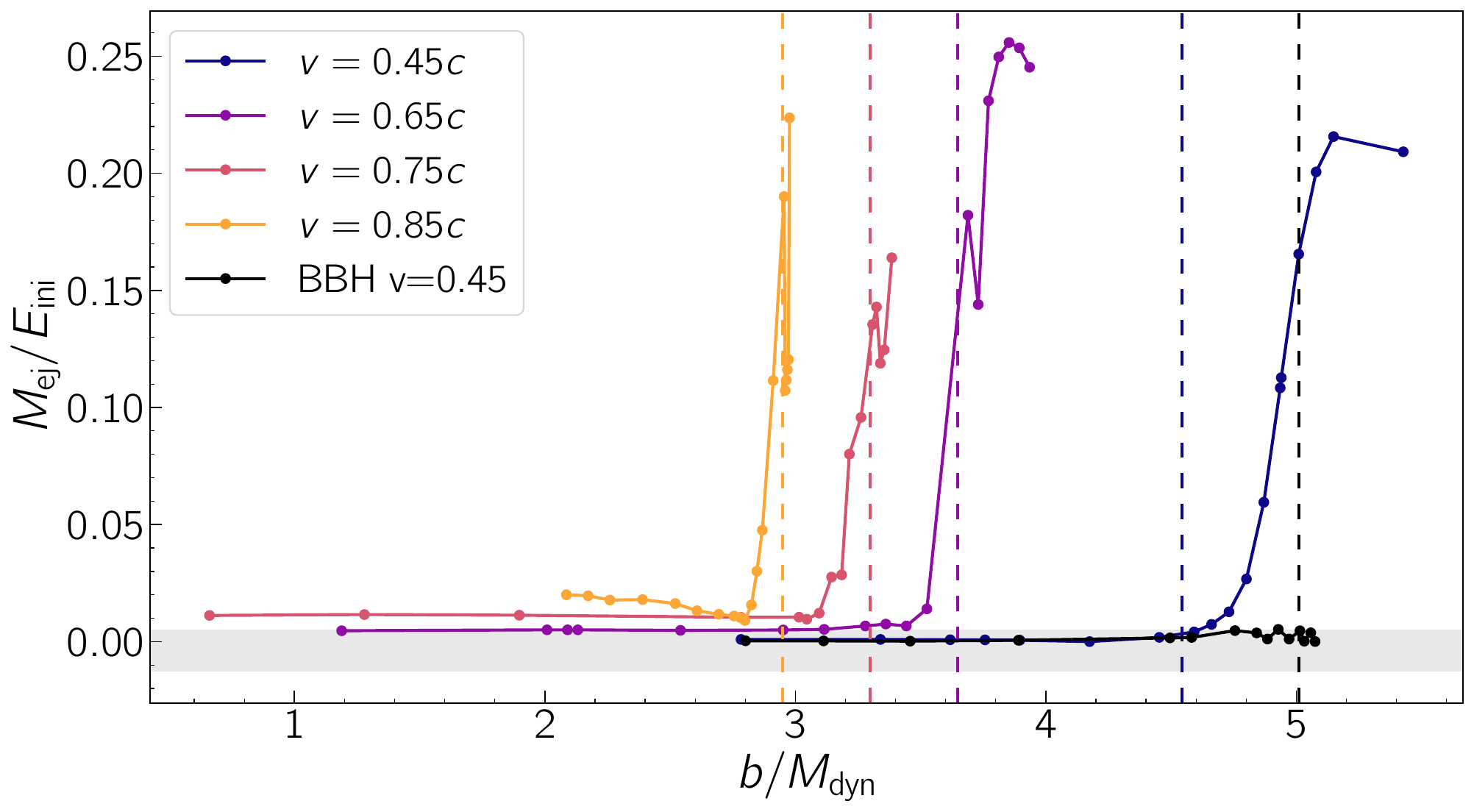}  \hfill
  \includegraphics[width=0.49\textwidth]{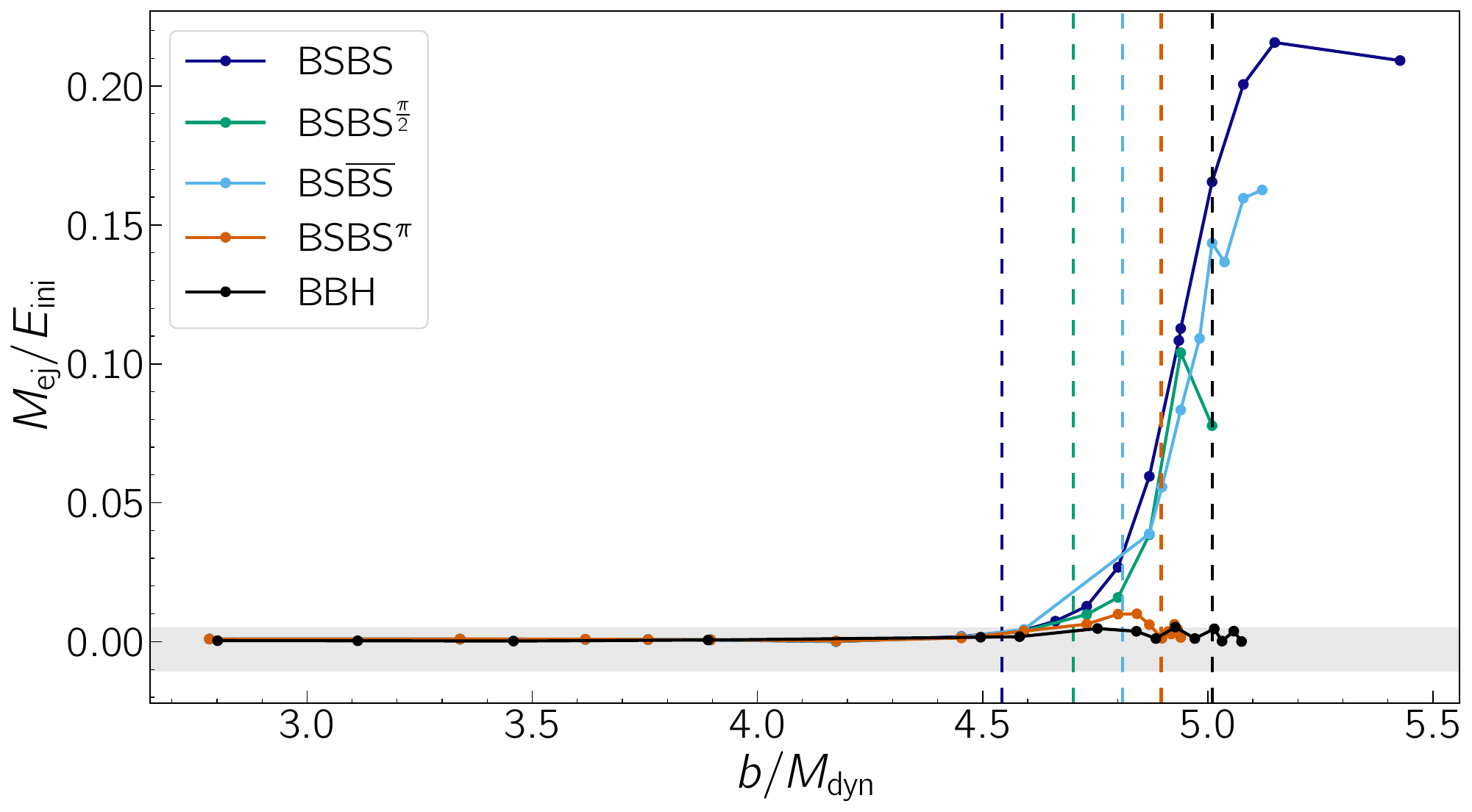}
  \caption{The energy $M_{\rm ej}$ remaining outside the remnant BH
           is shown in units of $E_{\rm ini}$ as a function of
           $b/M_{\rm dyn}$. The left panel displays the results for
           the BSBS binaries with $v=0.45c$ to $0.85c$ and the BBH
           with $v=0.45c$.  The right panel shows the results for
           all BS configurations and the BBH at $v=0.45c$. The
           vertical dashed lines mark the critical
           threshold $b^\ast$ and
           the shaded band, $|M_{\rm ej}|/E_{\rm ini}\lesssim
           5\times10^{-3}$, indicates the numerical accuracy estimated
           from the BBH configurations where $M_{\rm ej}$ vanishes
           in the continuum limit.
          }
  \label{fig:Mej}
\end{figure*}
Finally, following the diagnostic of Sec.~\ref{subsec:Mej}, we
display in Fig.~\ref{fig:Mej} the ejected mass-energy $M_{\rm ej}$
remaining outside the remnant BH, normalized by the ADM energy
$E_{\rm ini}$.  For the BBH collisions at $v=0.45c$, where $M_{\rm
ej}$ vanishes analytically, we find $|M_{\rm ej}|/E_{\rm
ini}\lesssim5\times10^{-3}$ throughout the sequence (shaded region),
which establishes the numerical accuracy of this diagnostic. We
note that the BSBS sequences in this figure reveal small but nonzero
values of $M_{\rm ej}$ at small impact parameters; we do not interpret
this small signal as physical, but rather as an artifact of numerical
noise; in any case, it is at least an order of magnitude below the
relevant $M_{\rm ej}$ we observe near $b^{\ast}$.

The dependence {of $M_{\rm ej}(b)$} on the collision velocity for
the in-phase BSBS binaries is shown in the left panel of
Fig.~\ref{fig:Mej}. For small impact parameter, $M_{\rm ej}$ is
small for all velocities, but we observe a steep increase near
$b^{\ast}$, reaching values in the range from $M_{\rm ej}/E_{\rm
ini}\simeq0.15$ to $0.26$ at large impact parameters.  Recalling
the left panel of Fig.~\ref{fig:spin_vall}, we see that the maximal
remnant spin for the in-phase BSBS binary sequence is realised at an
impact parameter below $b^{\ast}$ for $v\ge 0.65c$ and larger than $b^{\ast}$
for $v=0.45c$.  Translated into the ejected mass, this implies that
the rapid increase in ejected matter approximately coincides with
the largest remnant spins for $v\ge 0.65c$ but occurs in the regime
of decreasing final spin for the smaller $v=0.45c$, i.e.~slightly
above $b^{\ast}$.  In contrast to the delayed collapse to a BH found for
BSBS binaries (see Sec.~\ref{sec:res_hyperdense}), which disappears
for $v\gtrsim0.65c$, the effect of significant ejection of matter
persists for all velocities considered here. {This is the only result which indicates that the matter-does-not-matter conjecture might not be truly realised up to the highest velocity, $v\geq0.85c$, considered in this work.}

In the right panel of Fig.~\ref{fig:Mej}, we show $M_{\rm ej}/E_{\rm
ini}$ for different BS configurations with $v=0.45c$. Once again,
for small impact parameters $M_{\rm ej}$ remains small for all
configurations.  Near the threshold, however, a substantial fraction
of the scalar matter remains outside the horizon, and the configurations
follow the same ordering as for the remnant spin: the attractive
BSBS binary leaves the largest amount of scalar matter outside the
remnant, followed by the BS$\overline{\rm BS}$ and BSBS$^{\frac{\pi}{2}}$
binaries, while the repulsive BSBS$^\pi$ binary is barely distinguishable
from the BBH. This further illustrates that BSBS$^\pi$ is the most
BH-like of our configurations.  We emphasize a rather
surprising implication of this result: since the BSBS${}^{\pi}$ can
barely deposit any angular momentum into scalar debris, one might
expect this family to result in larger remnant spins, contrary to
what we observe in Fig.~\ref{fig:spin_vall}.  It seems that for
some non-evident reason, radiation of angular momentum in GWs
dominates over its storage in scalar debris.

\section{Conclusions}
\label{sec:conclusions}
We have performed NR simulations of grazing collisions of highly
compact BSs at velocities $v=0.45c$--$0.85c$ and compared them with
BBH collisions at $v=0.45c$, and $v\simeq0.75c$ {to study the scaling
of the number of GW cycles near the threshold of immediate merger,
to explore the dimensionless spins of remnants close to extremality, and} to
determine when and how the scalar matter leaves an imprint on the
dynamics of the encounter, the emitted GW signal and the properties
of the remnant. {Overall, we find matter effects in the BS binary collisions
to become less significant for larger velocities, in agreement with
the matter-does-not-matter conjecture in the ultra-relativistic
limit. The various matter effects we have analyzed, however, do not
all start disappearing at the same velocity.} 

We have shown that the logarithmic scaling of the number of
GW cycles near the threshold $b^{\ast}$, previously
established for BBHs, also holds for the sequence of BS binaries
considered in this work. The threshold $b^\ast$ decreases with the
collision velocity, which can be understood heuristically in terms
of the effective potential of the binary. Furthermore, $b^{\ast}$ provides
a natural reference {for normalizing the impact parameter in the
comparison of } all other diagnostics.
At fixed velocity, the variation of $b^\ast$ for BS
binary systems with the scalar-phase offset defies the expectation
obtained from the point-particle picture~\cite{Damour:2025oys,
Damour:2026asn};we find $b^\ast$ increases instead of decreases with increased phase offset. Although we do not see a direct causal relation between this and the other observed matter effects, we cannot discard the possibility that BS's finite-size effects play a nonnegligible role in the binary dynamics considered. Likewise, we cannot rule out that the effective potential picture simply breaks down with strong nonlinear gravitational dynamics.

Near the $b^\ast$ threshold, some BS binary configurations enter a transient
stage where they form a hypermassive star, which gradually sheds
excess angular momentum and eventually collapses into a BH. This phenomenon is analogous to the formation
of hypermassive stars in binary NS mergers. For
these configurations, the number of GW cycles $N_{\rm
GW}$ also includes a significant
contribution which is \textit{not}
due to orbital motion.

In this work, we have computed $b^{\ast}$ from the scaling of $N_{\rm GW}$ alone. Since a hyperdense star  can increase the number of GW cycles, it is possible that our critical threshold $b^{\ast}$ computed as such no longer defines the threshold of immediate merger, originaly defined as as the separatrix between immediate and delayed mergers. Such a deviation might provide insight on the unexpected increase of $b^\ast$ with increased phase offset mentioned before. We leave an investigations of this possibility for future work.

A matter effect that
persists up to at least $v=0.85c$ is the amount $M_{\rm ej}/M_{\rm
dyn}$ of ejected scalar matter which peaks between $16\,\%$ and
$26\,\%$ for the in-phase BSBS families with no indication of
disappearing at our largest velocities.

In terms of the magnitude
of energy and angular momentum radiated in GWs, the BS
configurations deviate notably from their BH counterparts up to at
least $v=0.75c$. Instead of a peak, a plateau is found near $b^{\ast}$ in both $J_{\rm rad}$ and in $E_{\rm rad}$ for any BS binaries with $v=0.45c$. We explain this matter effect with the presence of ejected energy in all the BS sequences plus the presence of a hyperdense transient BS in the in-phase BSBS and the BS$\overline{\text{BS}}$ sequences. At fixed velocity $v$, the BS
sequences mostly radiate less than the BH binaries with equal
$b/b^{\ast}$; one exception to this rule is the repulsive BSBS${}^{\pi}$
family whose radiative efficiency is comparable to that of BHs for
a wide range of impact parameters. As velocity is increased, the plateau in the radiated quantities together with the formation of hyperdense stars disappears, emission increases overall approaching the limit of the BBH case. We also note that BBS require a higher boost to emit the same fractional angular momentum as a BBH does, which remains the most efficient at emitting GWs.

With regard to the production of near-extremal remnants, our results
demonstrate that BS binaries produce remnants with {slightly} larger
maximal spins than BBHs {for} all velocities and for all scalar
interactions although this effect is marginal and within
numerical uncertainty for the BSBS${}^{\pi}$ sequence. This result
can be explained in terms of the conserved angular momentum budget:
BS binaries radiate less angular momentum in GWs than BH binaries,
and consequently retain more in the remnant. None of our remnants,
however, gets very close to extremality, with maximal spins capped
at $j_f^{\rm AH}\simeq0.96$. At $v=0.45c$, {the maximum spin
is realized at an impact parameter that varies with the scalar
dephasing. In particular,} the remnant spin peaks at $b>b^{\ast}$ for
the in-phase sequence.

We can summarize the ``BH likeness'' of our BS binaries as
follows. 
For a velocity $v=0.45c$, we can order the BS binary families in
increasing degree of ``BH likeness'' as follows.
\begin{enumerate}
    \item
    The in-phase BSBS sequence deviates most strongly from the
    behaviour of BH binaries and produces the most rapidly spinning
    remnants.  It radiates the least energy and angular momentum
    and leaves the largest amount of scalar matter outside the
    horizon. Finally, BSBS collisions can merge into hypermassive
    stars before collapsing into a BH.
    \item
    The BSBS$^\frac{\pi}{2}$ and BS$\overline{\rm BS}$ exhibit
    features slightly closer to those from BH binaries. They radiate
    slightly more energy and angular momentum than the in-phase
    BSBS sequence, their remnants have a slightly smaller spin and
    they can result in moderate amounts of ejected matter. In one
    regard, however, they differ from each other: the BS$\overline{\rm
    BS}$ binaries can form a hypermassive star, whereas no member
    of the BSBS$^\frac{\pi}{2}$ family does.
    \item
    The repulsive BSBS$^{\pi}$ binary family resembles BH binaries
    most closely in all our diagnostics. Its maximal spin is
    essentially equal to that of the BH family, its radiated energy
    displays the same sharp maximum near the threshold $b^\ast$ and
    none of its collisions leaves more than about $1\%$ of the
    initial energy in the form of ejected matter.
\end{enumerate}
This pattern is quite remarkable and differs from observations made
in simulations of BS scattering and quasi-circular BS inspirals at
mildly relativsitic velocities. For those configurations, it is the
BSBS$^{\frac{\pi}{2}}$ and BS$\overline{\rm BS}$ binaries that most
closely resembles a BBH~\cite{Damour:2025oys, Evstafyeva:2024qvp}.
We interpret the different outcome in our grazing collisions as a
combination of two effects: (i) the repulsive interaction of the
BSBS$^{\pi}$ binary keeps the stars apart and thereby reduces strong
overlap of the two BSs' scalar fields; (ii) contrary to inspirals
and scattering, the relatively large boost velocities still facilitate
a rather abrupt merger once the repulsive interaction is overcome,
so that effects due to scalar interaction have little time to
accumulate.

Our work points the way to various natural extensions.  A broader
exploration of the parameter space, including higher $b$ values, unequal masses and a
wider range of scalar potential functions will shed light on how
generically our results apply to compact but horizonless objects.
More extreme -ass ratios will furthermore be particularly interesting
to study zoom-whirl behaviour in more detail with weaker dissipation
through GW emission. In view of the recent literature results for
BH collisions with Lorentz factors $\gtrsim 5$ \cite{Zhu:2026mhn},
it will also be interesting to reassess the maximal radiative
efficiency of BS collisions at very large speeds. Obtaining a robust
diagnostic for the trajectories of BS binaries would help shedding
more light on the meaning of $b^{\ast}$ and to what extent its significance
is retained when hypermassive stars form. Our results also indicate
that attractive matter interaction increases the remnant's maximal
spin; uncovering yet stronger attractive forces and further
finetuning of the impact parameter  may push us closer to extremal
remnants. Finally, the exploration of grazing collisions may be
extended to ultracompact objects including BH mimickers
\cite{Marks:2025jpt, Evstafyeva:2025mvx} and perhaps even regularized
BH models \cite{Brustein:2023cvf}.

\section*{Acknowledgments}
DC\@ acknowledges support from the Isaac Newton Trust, the Leverhulme Trust Early Career Fellowship ECF-2025-424 and King's College Cambridge. 
We acknowledge support by the NSF Grants No.~PHY-090003, No.~PHY-2513337 and No.~AST-2307146, DiRAC project APP53028 - ExGraves, STFC capital Grants No.~ST/P002307/1, No.~ST/R002452/1, No.~ST/I006285/1 and No.~ST/V005618/1, STFC operations Grant No.~ST/R00689X/1. Computations were done on the DiRAC Data Intensive services CSD3 at the University of Cambridge's University Information Services, the DiRAC Memory Intensive service Cosma8, Cosma7 at Durham University's Institute for Computational Cosmology, Swirles and Fawcett
of the University of Cambridge's Department of Applied Mathematics and Theoretical Physics, Stampede 3
of the Texas Advanced Computing Center, and Expanse at the San Diego Supercomputing Center.
CSD3, Cosma 7 and Cosma 8 are managed on behalf of the STFC DiRAC HPC Facility funded by BEIS, UKRI and STFC capital funding, Durham University and STFC operations grants.\\

\section*{AI Use Disclosure}
Diagnostic scripts anad grammatical corrections were reviewed with limited AI assistance. The authors take full responsibility for the scientific content and the validity of the results.
\bibliography{ref}
\end{document}